\documentclass[11pt]{article}
\usepackage[margin=1in]{geometry}
\usepackage{bm}
\usepackage{amsmath, amssymb, amsthm}
\usepackage{mathtools}
\usepackage{graphicx}
\usepackage{float}
\usepackage{placeins}

\usepackage{enumitem}
\usepackage{needspace}
\usepackage{subcaption}
\usepackage{booktabs}
\usepackage{xurl}
\usepackage[hidelinks]{hyperref}
\usepackage{cleveref}
\usepackage{algorithm}
\usepackage{algpseudocode}
\usepackage[authoryear, round]{natbib}
\usepackage{caption}
\usepackage{xcolor}
\newcommand{\sweepedit}[1]{{#1}}
\newcommand{\reviewmark}[1]{#1}
\usepackage{titlesec}
\titlespacing*{\section}{0pt}{2.3ex plus .5ex minus .2ex}{1ex plus .2ex}
\titlespacing*{\subsection}{0pt}{1.8ex plus .4ex minus .2ex}{.7ex plus .2ex}
\titlespacing*{\subsubsection}{0pt}{1.5ex plus .3ex minus .2ex}{.5ex plus .2ex}
\AtBeginDocument{%
  \setlength{\abovedisplayskip}{8pt plus 2pt minus 2pt}%
  \setlength{\belowdisplayskip}{8pt plus 2pt minus 2pt}%
  \setlength{\abovedisplayshortskip}{3pt plus 1pt}%
  \setlength{\belowdisplayshortskip}{6pt plus 2pt minus 2pt}%
}
\titleformat{\paragraph}
  {\normalfont\normalsize\bfseries}{\theparagraph}{1em}{}
\titlespacing*{\paragraph}{0pt}{1.5ex plus 0.5ex minus 0.2ex}{0.5ex plus 0.2ex}
\crefformat{equation}{(#2#1#3)}
\crefrangeformat{equation}{(#3#1#4) to~(#5#2#6)}

\theoremstyle{plain}

\newtheorem{proposition}{Proposition}[section]

\theoremstyle{definition}

\theoremstyle{remark}

\newcommand{\E}{\mathbb{E}}
\newcommand{\R}{\mathbb{R}}

\newcommand{\calA}{\mathcal{A}}

\newcommand{\calL}{\mathcal{L}}

\newcommand{\bla}{\boldsymbol{\lambda}}
\newcommand{\dif}{\,\mathrm{d}}

\title{\Large Calibrating Local Rough Volatility Models:\\
A Lifted Optimal-Transport Formulation Solved by Neural Operators}
\author{%
  Liexin Cheng\textsuperscript{1,2}\qquad
  Xue Cheng\textsuperscript{2}\qquad
  Shuaiqiang Liu\textsuperscript{1}\\[0.45em]
  \small\textsuperscript{1}Mathematical Institute, Utrecht University\\
  \small\textsuperscript{2}School of Mathematical Sciences, Peking University
}
\hypersetup{pdfauthor={Liexin Cheng, Xue Cheng, Shuaiqiang Liu}}
\date{}

\begin{document}
\maketitle

\begin{abstract}
We develop a method for repeatedly calibrating local stochastic volatility models to European option prices using rough Heston as a reference model.
A finite-factor Markovian approximation of the rough variance dynamics leads to a semimartingale optimal transport problem with option prices as equality constraints and deviations from the reference characteristics as a cost.
We derive the dual Hamilton--Jacobi--Bellman equation and an explicit feedback formula for the optimal spot variance.
A physics-informed DeepONet learns the family of dual solutions offline, allowing the trained operator to be reused as option quotes change.
We test the method on model-generated quotes for local Heston and local lifted Heston.
For the three- and five-factor lifted models, pricing all $25$ calls at a fixed dual vector on one CPU thread takes an average of $0.63$ and $0.80$ ms, respectively. The corresponding mean absolute calibration errors in implied volatility are $1.73$ and $1.86$ basis points.
\end{abstract}

{\fontsize{10}{10.5}\selectfont\tableofcontents}

\section{Introduction}
\label{sec:intro}

{Option-pricing models should reconcile observed market prices with a coherent specification of future dynamics. Calibration errors affect valuation, hedging, and risk measurement, while changing quotes require repeated recalibration. A practical calibration method should therefore balance price consistency, modeling flexibility, and computational cost.}

{Local stochastic volatility (LSV) models combine stochastic variance dynamics with a time- and state-dependent spot coefficient. Classical stochastic-volatility specifications include the square-root variance model of \citet{heston1993closed} and the SABR model of \citet{hagan2002managing}; \citet{bates1996jumps} extend stochastic volatility to include jumps. The local spot coefficient adds flexibility for \sweepedit{calibrating to an implied-volatility surface} that a small parameter set need not reproduce.}

{The rough-volatility perspective of \citet{gatheral2018volatility} extends this framework to path-dependent, non-Markovian variance dynamics. In contrast to a regular diffusion model, the current spot and variance do not in general summarize the information needed to describe future evolution. Incorporating this memory into a local volatility specification makes calibration more demanding, both in formulating the model and in computing its prices.}

{Price consistency alone does not determine a unique local model. Among models that reproduce the observed option prices, we select one that minimizes the cost of deviating from the reference characteristics. \citet{guo2022calibration} formulate this selection problem as semimartingale optimal transport for continuous diffusions with absolutely continuous characteristics. Under their assumptions, convex duality reduces calibration to a finite-dimensional optimization whose objective is determined by a nonlinear Hamilton--Jacobi--Bellman (HJB) equation.}

\sweepedit{Conventional partial differential equation (PDE) methods for the dual problem require repeated HJB solves as the dual vector changes. The cost of spatial grids also grows rapidly with the state dimension, and a finite-dimensional diffusion state does not directly represent rough-volatility memory. Related grid-based LSV methods include \citet{engelmann2021calibrating}.}

{We exemplify the calibration problem with rough Heston and combine a finite-dimensional Markovian lift, semimartingale optimal transport, and physics-informed operator learning. Following \citet{abijaberlifting2022}, we approximate the Volterra kernel by a finite sum of exponentials to obtain a multifactor diffusion. At a fixed factor count, we retain its variance dynamics and calibrate the spot variance through the dual HJB, obtaining a \emph{local lifted Heston model}. This gives a fixed-factor approximation to local rough Heston calibration. A complementary approach is developed by \citet{bank2025rough}, who treat calibration directly through a rough PDE.}

{To avoid a new HJB solve at each dual iterate, we learn the solution operator over a prescribed dual domain using the DeepONet representation of \citet{lu2021learning} and the physics-informed approach of \citet{wang2021learning}. The branch network encodes the dual vector, and the trunk network evaluates the HJB solution at a space--time query. Temporal masks and jump losses represent the maturity conditions; PDE residuals, dual-derivative residuals, and an anchor at the reference prices guide training. With the weights fixed, \sweepedit{we calibrate the dual vector to the target prices and evaluate the calibrated model on held-out calls.}}

Our contributions are as follows:
\begin{enumerate}[nosep]
\item \textbf{{A lifted formulation for local rough calibration.}}
{We derive the fixed-dimensional dual HJB and its explicit spot-variance feedback for a lifted rough Heston reference model. The local Heston case follows by constant-kernel specialization.}

\item \textbf{{Offline learning of the HJB solution operator.}}
{We learn the family of HJB solutions over dual inputs using a physics-informed DeepONet. The representation combines temporal masking with value and derivative losses to accommodate multiple option maturities.}

\item \textbf{{Efficient repeated calibration in higher dimensions.}}
{Our numerical experiments show that reusing the trained operator substantially reduces the cost of pricing options as quotes change while maintaining high calibration accuracy. By avoiding a new HJB solve on a tensor-product grid at each dual iterate, we circumvent the exponential growth in the number of grid points as the number of volatility factors increases.}

\end{enumerate}

{The paper is structured as follows. Section~\ref{sec:rough_models} introduces LSV dynamics and the Markovian approximation of rough Heston. Section~\ref{sec:foundations} formulates the calibration problem and derives its dual HJB and local Heston reduction. Section~\ref{sec:our_method} presents the neural operator, training, online calibration and error analysis. Section~\ref{sec:experiments} reports the local Heston and local lifted Heston experiments. Section~\ref{sec:conclusions} summarizes the findings and practical limitations.}

\section{{LSV models and lifted rough-volatility dynamics}}
\label{sec:rough_models}

{We introduce a general LSV specification and construct a finite-dimensional approximation of rough Heston using an exponential representation of its Volterra kernel.}

\subsection{{LSV models}}
\label{sec:general_lsv}

{Let $(\Omega,\mathcal F,\mathbb Q)$ be a probability space with a filtration $\{\mathcal F_t\}_{0\le t\le T}$ satisfying the usual conditions. Under the risk-neutral measure $\mathbb Q$, the normalized log-price $Z_t=\log(S_t/S_0)$ satisfies}

{
\begin{equation}
\dif Z_t=\bigl(r-q-\tfrac12\sigma^2(t,Z_t,V_t)\bigr)\dif t
          +\sigma(t,Z_t,V_t)\dif W_t^Z,
\label{eq:general_lsv_sde}
\end{equation}
}

\par\noindent{where $r$ and $q$ are the constant interest rate and dividend yield, and $V$ is a continuous scalar variance process adapted to $\mathcal G_t=\mathcal N\vee\sigma(W_s^V:0\le s\le t)\subseteq\mathcal F_t$, with $\mathcal N$ the $\mathbb Q$-null sets in $\mathcal F$. The volatility function $\sigma\ge0$ is deterministic and measurable; write $\sigma_t=\sigma(t,Z_t,V_t)$. The Brownian motion $W^Z$ decomposes as}
{
\begin{equation*}
\dif W_t^Z=\rho_t\dif W_t^V+\sqrt{1-\rho_t^2}\dif W_t^\perp,
\end{equation*}
}
\par\noindent{where $W^\perp$ is an $\{\mathcal F_t\}$-Brownian motion independent of $\mathcal G_t$, $W^V$ is a $\{\mathcal G_t\}$-Brownian motion, and $\rho$ is $\{\mathcal F_t\}$-progressively measurable with values in $[-1,1]$.}

{A common LSV specification uses the multiplicative spot coefficient $\sigma(t,Z_t,V_t)=\sigma_{\mathrm{loc}}(t,Z_t)\sqrt{V_t}$ for nonnegative $V_t$, where $\sigma_{\mathrm{loc}}$ is a deterministic local function; see \citet{jex1999pricing}, \citet{ren2007calibrating}, and \citet{guyon2012being}. The general formulation in \cref{eq:general_lsv_sde} does not impose this factorization.}

{The local Heston model is an LSV model of the form \eqref{eq:general_lsv_sde} with $V$ given by the Cox--Ingersoll--Ross (CIR) process used in \citet{heston1993closed},}
{
\begin{equation}
\dif V_t=\kappa(\theta-V_t)\dif t+\sweepedit{\nu}\sqrt{V_t}\dif W_t^V,
\label{eq:heston_reference_sde}
\end{equation}
}

\par\noindent{where the initial variance $V_0>0$, the mean-reversion speed $\kappa>0$, the long-run variance $\theta>0$, and the volatility of volatility $\nu>0$ are treated as known during calibration.}

{A local rough Heston model instead uses the path-dependent, non-Markovian Volterra variance specification of \citet{eleuch2019characteristic}:
\begin{equation}
  V_{t}
  \;=\;
  V_{0} + \int_{0}^{t} K(t-s)\,\kappa(\theta - V_{s})\,\dif s
  \;+\;
  \int_{0}^{t} K(t-s)\,\nu\sqrt{V_{s}}\,\dif W_{s}^{V},
\label{eq:rough_heston_variance}
\end{equation}
where $K(t)=t^{H-1/2}/\Gamma(H+\tfrac12)$ with Hurst parameter $H\in(0,\tfrac12)$, and $\nu>0$ is the volatility-of-volatility coefficient. Both examples retain the general spot volatility $\sigma$ and correlation $\rho_t$ of the LSV specification.}

\subsection{{Lifted approximation of rough Heston}}
\label{sec:rough_lifted_models}
\label{sec:lift}

{Following \citet{abijaberlifting2022}, we construct a finite-dimensional Markovian approximation of \cref{eq:rough_heston_variance} using an exponential-kernel representation. With $a=H+\tfrac12\in(\tfrac12,1)$, its Laplace representation is}
{
\begin{equation*}
K(t)=\int_0^\infty e^{-xt}\,\mu(\dif x),\qquad
\mu(\dif x)=\frac{x^{-a}}{\Gamma(a)\Gamma(1-a)}\dif x.
\end{equation*}
}
{Replacing the positive measure $\mu$ by $n$ weighted atoms gives}
{
\begin{equation*}
  K(t) \;\approx\; K^{n}(t) \;=\; \sum_{i=1}^{n} w_{i}\,e^{-x_{i}t},
\end{equation*}
}
\par\noindent{where $w_i>0$ are weights and $x_i>0$ are decay rates. For the fractional kernel, the geometric-partition rule with $r_n=1+10\,n^{-0.9}$ gives}
{
\begin{equation*}
  w_{i}
  = \frac{(r_{n}^{1-a}-1)\,r_{n}^{(1-a)(i-1-n/2)}}
         {\Gamma(a)\,\Gamma(2-a)},
  \qquad
  x_{i}
  = \frac{(1-a)(r_{n}^{2-a}-1)\,r_{n}^{i-1-n/2}}
         {(2-a)(r_{n}^{1-a}-1)},
\end{equation*}
}
\par\noindent for $i=1,\ldots,n$.

{Let $\bm V_t=(V_t^1,\ldots,V_t^n)$ collect the variance factors and set $X_t=(Z_t,\bm V_t)$. The aggregate variance $V_t=V(t,\bm V_t)$ is the affine functional}
{
\begin{equation*}
  V(t,\bm{V}_{t})
  \;=\; g_{0}^{n}(t) + \sum_{i=1}^{n} w_{i}\,V_{t}^{i},
\end{equation*}
}
\par\noindent{with deterministic input curve}
{
\begin{equation*}
  g_{0}^{n}(t)
  = V_{0} + \kappa\theta\sum_{i=1}^{n}w_{i}\,\frac{1-e^{-x_{i}t}}{x_{i}},
\end{equation*}
}
\par\noindent{The corresponding variance-factor dynamics are}
{
\begin{equation*}
\dif V_t^i=\bigl(-x_iV_t^i-\kappa V(t,\bm V_t)\bigr)\dif t
           +\nu\sqrt{V(t,\bm V_t)}\dif W_t^V,
           \quad i=1,\ldots,n,\quad V_0^i=0.
\end{equation*}
}
{The factors share the Brownian driver $W^V$ and have distinct decay rates. Their joint state gives a finite-dimensional Markov representation of the approximated Volterra dynamics. Individual factors may be negative; the variance constraint is $V(t,\bm v)>0$.}

With spot variance $V(t,\bm V_t)$ and constant correlation $\bar\rho$, this is the affine lifted Heston model. Replacing its spot variance by the calibrated feedback gives a local lifted Heston model. At finite $n$, both are diffusion models rather than exact rough Heston dynamics.

{Under the kernel-approximation conditions of \citet{abijaberlifting2022}, the resulting lifted variance processes $V(t,\bm V_t)$ converge weakly to the variance process in \cref{eq:rough_heston_variance} as $n\to\infty$.}

\section{{Calibration of local rough Heston model}}
\label{sec:foundations}

At a fixed factor count, we calibrate the local spot variance while retaining the variance-factor dynamics of the reference model. We first formulate the primal calibration problem, derive its dual HJB and explicit feedback, and then specialize the formulation to local Heston.

\subsection{{Primal formulation}}
\label{sec:primal}

{Fix a horizon $T>0$ and use the $n$-factor lifted rough Heston model of Section~\ref{sec:rough_lifted_models} to approximate the rough Heston variance dynamics. The lifted state $X_t=(Z_t,\bm V_t)$ has dimension $d=n+1$ and initial point $\bm x_0=(0,\bm0)$. We take this diffusion as the reference model. It has spot variance $V(t,\bm V_t)$ and constant correlation $\bar\rho\in(-1,1)$.}

{We retain the lifted variance-factor dynamics and spot--factor covariances while calibrating the spot variance as a function of the lifted state. At $\bm x=(z,\bm v)$, write $v=V(t,\bm v)>0$, $b=\sigma^2(t,\bm x)\ge\bar\rho^2v$, and $\bm1=(1,\ldots,1)^\top\in\R^n$. The drift vector and diffusion matrix are}
{
\begin{equation*}
\alpha(t,\bm v;b)=
\begin{pmatrix}
r-q-b/2\\
-x_1v_1-\kappa v\\
\vdots\\
-x_nv_n-\kappa v
\end{pmatrix},
\qquad
\Sigma(t,\bm v;b)=
\begin{pmatrix}
\bar\rho\sqrt v & \sqrt{b-\bar\rho^2v}\\
\nu\sqrt v\,\bm1 & \bm0
\end{pmatrix}.
\end{equation*}
}
\par\noindent{With $b_t=\sigma_t^2$, the controlled lifted dynamics are}
{
\begin{equation*}
\dif X_t=\alpha(t,\bm V_t;b_t)\dif t
+\Sigma(t,\bm V_t;b_t)
\begin{pmatrix}\dif W_t^V\\\dif W_t^\perp\end{pmatrix}.
\end{equation*}
}
\par\noindent{Thus the spot--variance-driver correlation is $\rho_t=\bar\rho\sqrt{V(t,\bm V_t)}/\sigma_t$, and the instantaneous covariance matrix is}
{
\begin{equation*}
\beta(t,\bm v;b)=\Sigma(t,\bm v;b)\Sigma(t,\bm v;b)^\top=
\begin{pmatrix}
b & \bar\rho\nu v\,\bm1^\top\\
\bar\rho\nu v\,\bm1 & \nu^2v\,\bm1\bm1^\top
\end{pmatrix}.
\end{equation*}
}
\par\noindent{The admissible drift--covariance pairs form the set}
{
\begin{equation*}
\Gamma(t,\bm v)
:=\bigl\{(\alpha(t,\bm v;b),\beta(t,\bm v;b)):
b\ge\bar\rho^2v\bigr\}.
\end{equation*}
}
\par\noindent{Only $\beta_{11}$ is free; it also determines the spot drift. Let $\mathcal P$ denote the laws of these lifted dynamics with integrable drift and covariance. Under $\mathbb P\in\mathcal P$, write their characteristics as $\alpha_t^{\mathbb P}$ and $\beta_t^{\mathbb P}$.}

{For $m$ European claims with maturities $\tau_i\in(0,T]$, where $T=\max_i\tau_i$, let $G_i:\R^d\to\R$ be their payoff functions with discounting included, and let $c_i=c_i^{\mathrm{mkt}}$ be their market prices. The theoretical duality argument uses the bounded-continuous-payoff setting of \citet{guo2022calibration}; the call-option computations use a truncated spatial domain. Write $\bm c=(c_i)_{i=1}^m$, $\bm\tau=(\tau_i)_{i=1}^m$, $G=(G_i)_{i=1}^m$, and $\mu_0=\delta_{\bm x_0}$. The calibration-consistent laws form the set}
{
\begin{equation*}
\calA(\mu_0,\bm\tau,\bm c,G)
:=\left\{\mathbb P\in\mathcal P:
\mathbb P\circ X_0^{-1}=\mu_0,\quad
\E^{\mathbb P}[G_i(X_{\tau_i})]=c_i,\quad i=1,\ldots,m\right\}.
\end{equation*}
}

{Following \citet{guo2022calibration}, fix $p>1$ and set $A_p=1/(p+1)$, $B_p=1/(p-1)$, and $C_p=-2p/(p^2-1)$. Define the penalty}
{
\begin{equation*}
  \mathcal H(x, \bar{x}, s) =
  \begin{cases}
    A_p\!\Bigl(\dfrac{x-s}{\bar{x}-s}\Bigr)^{1+p}
    + B_p\!\Bigl(\dfrac{x-s}{\bar{x}-s}\Bigr)^{1-p} + C_p
    & x > s,\; \bar{x} > s, \\
    +\infty & \text{otherwise}
\end{cases},
\end{equation*}
}
\par\noindent{For fixed $\bar x>s$, the penalty $\mathcal H(\cdot,\bar x,s)$ is nonnegative and strictly convex on $(s,\infty)$, attaining its unique global minimum of zero at $x=\bar x$. For a penalty scale $c_s>0$, the running cost is}
{
{
\begin{equation*}
  F(t,\bm x,\alpha,\beta) =
  \begin{cases}
    c_s\cdot \mathcal H(\beta_{11},\, v,\, \bar\rho^{2}v) & (\alpha,\beta) \in \Gamma(t,\bm v), \\
    +\infty & \text{otherwise}
\end{cases}.
\end{equation*}
}
}
{With this cost and the observed-price constraints, the primal problem is}
{
\begin{equation}
\mathcal V=\inf_{\mathbb P\in\calA(\mu_0,\bm\tau,\bm c,G)}
\E^{\mathbb P}\int_0^T F(t,X_t,\alpha_t^{\mathbb P},\beta_t^{\mathbb P})\dif t.
\label{eq:primal_problem}
\end{equation}
}
\par\noindent{We call \eqref{eq:primal_problem} feasible if $\calA(\mu_0,\bm\tau,\bm c,G)$ is nonempty and $\mathcal V<\infty$. Let $\mathcal P_{\mathrm{loc}}(\mu_0,\bm\tau,\bm c,G)$ be the subset of $\calA(\mu_0,\bm\tau,\bm c,G)$ under which $X$ is a Markov diffusion with characteristics $\alpha^{\mathbb P}(t,X_t)$ and $\beta^{\mathbb P}(t,X_t)$. When a calibrated law admits a Markovian projection, that projection preserves its one-time marginals without increasing the expected cost. Hence}
{
\begin{equation}
\mathcal V
=\inf_{\mathbb P\in\mathcal P_{\mathrm{loc}}(\mu_0,\bm\tau,\bm c,G)}
\E^{\mathbb P}\int_0^T
F\bigl(t,X_t,\alpha^{\mathbb P}(t,X_t),\beta^{\mathbb P}(t,X_t)\bigr)\dif t.
\label{eq:primal_local}
\end{equation}
}

\subsection{{Dual formulation}}
\label{sec:dual}

{We use the semimartingale duality framework of \citet{guo2022calibration} for the local lifted Heston calibration problem. Let $\bla=(\lambda_i)_{i=1}^m\in\mathbb R^m$ be the dual vector associated with the market-price constraints, and let $\delta_{\tau_i}$ denote the Dirac measure in time at $\tau_i$. The subscript in $\phi_{\bla}$ records the dependence of the HJB solution on $\bla$ through the equation below.}

\begin{proposition}
\label{prop:dual}
Assume the regularity conditions of \citet[Proposition~3.7]{guo2022calibration}. If the primal problem \eqref{eq:primal_problem} is feasible, then its dual value equals the primal value:
{
\begin{equation}
\mathcal V=\sup_{\bla\in\mathbb R^m}
\left\{\sum_{i=1}^m\lambda_ic_i
-\int_{\R^d}\phi_{\bla}(\bm x,0)\,\mu_0(\dif\bm x)\right\},
\label{eq:dual_value}
\end{equation}
}
\par\noindent{where $\phi_{\bla}$ is the viscosity solution of the HJB equation}
{
\begin{align}
\partial_t\phi_{\bla}
&+\sum_{j=1}^m\lambda_jG_j\delta_{\tau_j}
+(r-q)\partial_z\phi_{\bla}
+\sum_{i=1}^n(-x_iv_i-\kappa v)\partial_{v_i}\phi_{\bla}
+\bar\rho\nu v\sum_{i=1}^n\partial_{zv_i}\phi_{\bla}
+\tfrac{\nu^2v}{2}\sum_{i,j=1}^n\partial_{v_iv_j}\phi_{\bla}
\notag\\
&+\sup_{b>\bar\rho^2v}
\left\{\tfrac b2(\partial_{zz}\phi_{\bla}-\partial_z\phi_{\bla})
-c_s\mathcal H(b,v,\bar\rho^2v)\right\}=0,
\label{eq:hjb_rough}
\end{align}
}
\par\noindent{for $v=V(t,\bm v)>0$, with terminal right trace $\phi_{\bla}(\cdot,T^+)=0$.}
{Where the required spatial derivatives exist, the supremum in \cref{eq:hjb_rough} is attained at}
{
\begin{equation}
\beta_{11}^*
=v\left[\bar\rho^2+(1-\bar\rho^2)
 \left(\frac{D_\sigma+\sqrt{D_\sigma^2+4}}{2}\right)^{1/p}\right],\qquad 
D_\sigma=\frac{(1-\bar\rho^2)v(\partial_{zz}\phi_{\bla}-\partial_z\phi_{\bla})}{2c_s}.
\label{eq:beta11_rough}
\end{equation}
}
\end{proposition}

\begin{proof}
{By \citet[Proposition~3.7]{guo2022calibration}, the dual value has the representation \eqref{eq:dual_value}, where $\phi_{\bla}$ is the viscosity solution of}
{
\begin{equation}
\partial_t\phi_{\bla}
+\sum_{i=1}^m\lambda_iG_i\delta_{\tau_i}
+F^*\!\left(t,\bm x,\nabla_{\bm x}\phi_{\bla},
 \tfrac12\nabla_{\bm x}^2\phi_{\bla}\right)=0,
\qquad 0<t<T.
\label{eq:hjb}
\end{equation}
}
\par\noindent{Here $F^*$ denotes the convex conjugate of $F$ with respect to the drift and covariance variables $(\alpha,\beta)$. Its arguments are a vector $\bm a=(a_1,\ldots,a_d)\in\mathbb R^d$ paired with $\alpha$, and a matrix $M=(M_{ij})\in\mathbb S^d$ paired with $\beta$ through $\operatorname{tr}(\beta M)$. The space $\mathbb S^d$ consists of real symmetric $d\times d$ matrices. In \cref{eq:hjb}, these arguments are $\bm a=\nabla_{\bm x}\phi_{\bla}$ and $M=\tfrac12\nabla_{\bm x}^2\phi_{\bla}$, respectively.}

{For $\bm x=(z,v_1,\ldots,v_n)$, define the conjugate by the supremum below. The affine constraints $\Gamma$ give its scalar reduction:}
{
\begin{align}
F^*(t,\bm x,\bm a,M)
&:=\sup_{(\alpha,\beta)\in\Gamma(t,\bm v)}
\{\alpha\cdot\bm a+\operatorname{tr}(\beta M)-F(t,\bm x,\alpha,\beta)\}
\label{eq:cost_conjugate}\\
&=(r-q)a_1+\sum_{i=1}^n(-x_iv_i-\kappa v)a_{i+1}
+2\bar\rho\nu v\sum_{i=1}^n M_{1,i+1}
+\nu^2v\sum_{i,j=1}^n M_{i+1,j+1}\notag\\
&\quad+\sup_{b>\bar\rho^2v}
\{(M_{11}-a_1/2)b-c_s\mathcal H(b,v,\bar\rho^2v)\}.\notag
\end{align}
}
\par\noindent{To evaluate the remaining scalar supremum, set $\ell=M_{11}-a_1/2$ and $\Delta=(1-\bar\rho^2)v>0$. The change of variable $b=\bar\rho^2v+\Delta y$, $y>0$, gives the scalar objective}
{
\begin{equation*}
g(y)=\bar\rho^2v\ell+\Delta\ell y
-c_s\left[\frac{y^{1+p}}{p+1}+\frac{y^{1-p}}{p-1}-\frac{2p}{p^2-1}\right].
\end{equation*}
}
\par\noindent{Strict concavity gives a unique maximizer $y_*>0$, determined by $y_*^p-y_*^{-p}=\Delta\ell/c_s$. Substituting $b^*=\bar\rho^2v+\Delta y_*$ gives the explicit conjugate value}
{
\begin{align*}
F^*(t,\bm x,\bm a,M)
&=(r-q)a_1+\sum_{i=1}^n(-x_iv_i-\kappa v)a_{i+1}
+2\bar\rho\nu v\sum_{i=1}^nM_{1,i+1}
+\nu^2v\sum_{i,j=1}^nM_{i+1,j+1}+\bar\rho^2v\ell\\
&\quad+c_s\left[\frac{p}{p+1}y_*^{1+p}
-\frac{p}{p-1}y_*^{1-p}+\frac{2p}{p^2-1}\right].
\end{align*}
}
\par\noindent{For the HJB arguments $\bm a=\nabla_{\bm x}\phi_{\bla}$ and $M=\tfrac12\nabla_{\bm x}^2\phi_{\bla}$, we have $\ell=(\partial_{zz}\phi_{\bla}-\partial_z\phi_{\bla})/2$, yielding \cref{eq:beta11_rough}. Substitution of the conjugate into \cref{eq:hjb} gives \cref{eq:hjb_rough}.}
\end{proof}

\par\noindent{Where the feedback \cref{eq:beta11_rough} is defined, the corresponding maximizing drift and covariance are}
\begin{equation}
\alpha^*(t,\bm x)=
\begin{pmatrix}
r-q-\beta_{11}^*/2\\
(-x_i v_i-\kappa v)_{i=1}^n
\end{pmatrix},\qquad
\beta^*(t,\bm x)=
\begin{pmatrix}
\beta_{11}^* & \bar\rho\nu v\,\bm1^\top\\
\bar\rho\nu v\,\bm1 & \nu^2v\,\bm1\bm1^\top
\end{pmatrix},
\label{eq:optimal_characteristics}
\end{equation}
\par\noindent{Here $v=V(t,\bm v)$ and $\bm1\in\R^n$ is the vector of ones; dependence on $\bla$ is through $\beta_{11}^*$.}

{For the dual objective $J(\bla)$ in \eqref{eq:dual_value}, differentiation of the HJB and the Feynman--Kac formula give the following pricing identity when differentiation with respect to $\bla$ is justified; see \citet[Lemma~4.5]{guo2022calibration}:}
{
\begin{equation}
\frac{\partial\phi_{\bla}}{\partial\lambda_i}(\bm x_0,0)
=\E^{\mathbb P_{\bla}}[G_i(X_{\tau_i})],
\qquad i=1,\ldots,m,
\label{eq:price_identity}
\end{equation}
}
\par\noindent{where $\mathbb P_{\bla}$ is an admissible law generated by the maximizing lifted characteristics for that dual vector. Consequently, $\partial_{\lambda_i}J=c_i-\partial_{\lambda_i}\phi_{\bla}(\bm x_0,0)$, so a differentiable interior dual maximizer satisfies the price constraints. At $\bla=\bm0$, $\phi_{\bm0}=0$ and \cref{eq:beta11_rough} reduces to $\beta_{11}^*=v$, recovering the lifted rough Heston reference model.}

\sweepedit{If the calibrated dynamics converge as the lifted kernel approaches the fractional kernel of Section~\ref{sec:rough_lifted_models}, the limiting model is a local rough Heston model. Even a few factors can suffice for accurate pricing when the kernel weights and decay rates are chosen appropriately. For $H=0.1$, \citet[Table~4]{bayerbreneis2023weak} report a maximum relative error of $0.19\%$ across the rough Heston implied volatility surface using five factors with their rule.}

\subsection{{Reduction to the local Heston case}}
\label{sec:heston_reduction}

{For the local Heston case, take $n=1$, $w_1=1$, and $x_1=0$, so that $K^1(t)=1$. Interpret $(1-e^{-x_1t})/x_1$ as $t$ by continuous extension at $x_1=0$. Then $V_t=V_0+\kappa\theta t+V_t^1$ follows the CIR dynamics \cref{eq:heston_reference_sde}. The state reduces to $X_t=(Z_t,V_t)$, with $\bm x_0=(0,V_0)$. Retaining these variance dynamics and imposing $\rho_t=\bar\rho\sqrt{V_t}/\sigma_t$ leaves the spot variance $\beta_{11}=\sigma^2(t,z,v)$ as the only free characteristic. The admissible set becomes}
{
\begin{equation*}
\Gamma_{\mathrm H}(v)=\bigl\{(\alpha,\beta)\in\R^2\times\mathbb S^2_+:\;
\alpha_1=r-q-\beta_{11}/2,\quad\alpha_2=\kappa(\theta-v),\quad 
\beta_{12}=\bar\rho\sweepedit{\nu} v,\quad\beta_{22}=\sweepedit{\nu}^2v\bigr\}.
\end{equation*}
}
\par\noindent{The local Heston primal problem is \eqref{eq:primal_problem} with initial law $\mu_0=\delta_{(0,V_0)}$. Here $\calA(\mu_0,\bm\tau,\bm c,G)$ consists of laws of $X=(Z,V)$ satisfying the market-price constraints and having characteristics in $\Gamma_{\mathrm H}(V_t)$. The running cost is $F(t,(z,v),\alpha,\beta)=c_s\mathcal H(\beta_{11},v,\bar\rho^2v)$ on $\Gamma_{\mathrm H}(v)$ and $+\infty$ otherwise.}

{Under the hypotheses of Proposition~\ref{prop:dual}, feasibility gives the dual representation \eqref{eq:dual_value}, with the local Heston HJB between maturities taking the form of \citet{guo2022calibration}:}
{
\begin{align}
  \partial_{t}\phi_{{\bla}}
  &+ (r-q)\partial_{z}\phi_{{\bla}}
   + \kappa(\theta-v)\partial_v\phi_{{\bla}}
   + \bar\rho\sweepedit{\nu} v\,\partial_{zv}\phi_{{\bla}} \notag\\
  &+ \tfrac{\sweepedit{\nu}^{2}v}{2}\partial_{vv}\phi_{{\bla}}
   + \sup_{b>\bar\rho^2v}\left\{
     \tfrac b2(\partial_{zz}\phi_{{\bla}}-\partial_z\phi_{{\bla}})
     -c_s\mathcal H(b,v,\bar\rho^2v)\right\}=0.
\label{eq:hjb_heston}
\end{align}
}
\par\noindent{The supremum is attained at $\beta_{11}^*$ in \cref{eq:beta11_rough}, with $v$ the CIR variance coordinate and $\phi_{\bla}$ the local Heston HJB solution. In these coordinates, \cref{eq:optimal_characteristics} becomes}
\begin{equation*}
\alpha^*=\begin{pmatrix}r-q-\beta_{11}^*/2\\\kappa(\theta-v)\end{pmatrix},\qquad
\beta^*=\begin{pmatrix}\beta_{11}^*&\bar\rho\sweepedit{\nu} v\\\bar\rho\sweepedit{\nu} v&\sweepedit{\nu}^2v\end{pmatrix}.
\end{equation*}
\par\noindent{This establishes the local Heston primal calibration problem and its dual HJB as the constant-kernel specialization of the local rough Heston framework.}

\section{Neural operator solution of the lifted HJB}
\label{sec:our_method}

The dual problem \eqref{eq:dual_value} is \sweepedit{then} solved by gradient-based optimization. At each iterate $\bla$, one solves the HJB backward in time, evaluates $J(\bla)$, and computes model prices to obtain the gradient from the price residuals through \cref{eq:price_identity}. The dual vector is then updated, and the procedure is repeated until the residuals meet a prescribed tolerance. To avoid these repeated HJB solves, we learn the solution operator $\bla\mapsto\phi_{\bla}$.

Our framework separates offline learning from online calibration. For a fixed reference model and instrument grid, a physics-informed DeepONet $\mathcal G_\vartheta$ learns the family of HJB solutions across dual inputs. Once trained, its weights remain fixed, and differentiation with respect to the dual input gives surrogate prices $\hat c_i(\bla)=\partial_{\lambda_i}\mathcal G_\vartheta(\bla)(\bm x_0,0)$, motivated by \cref{eq:price_identity}. Calibration to new market prices on the same grid then updates only $\bla$ within the training domain, reusing the learned operator without further HJB solves or network retraining.

\subsection{Physics-informed DeepONet: structure and loss components}

\subsubsection{Temporally masked DeepONet and HJB losses}
\label{sec:deeponet_review}
\label{sec:deeponet_bg}
\label{sec:hjb_loss}

The temporally masked physics-informed DeepONet $\mathcal G_\vartheta$ is a parameterized approximation to the solution operator $\mathcal G:\bla\mapsto\phi_{\bla}$: $\mathcal G_\vartheta(\bla)(\bm x,t)\approx\phi_{\bla}(\bm x,t)$ \citep{lu2021learning,wang2021learning}.

Group the instruments by their $N_T$ distinct maturities, written henceforth as $\tau_1<\cdots<\tau_{N_T}=T$. Here $G_{i,j}(\bm x)$ is the discounted payoff of the $j$th instrument at $\tau_i$, $j=1,\ldots,N_{K,i}$; this is the maturity-grouped notation for the payoff functions in Section~\ref{sec:primal}. The corresponding dual vector is
\[
\bla=(\lambda_{i,j})\in\R^m,
\qquad m=\sum_{i=1}^{N_T}N_{K,i}.
\]
Training samples $\bla$ from the dual box $[-\Lambda,\Lambda]^m$, with half-width $\Lambda>0$. The trunk receives $(\bm x,t)$ in a truncated domain $\mathcal D\subset\mathcal D_x\times[0,T]$, with $\mathcal D_x=[z_{\min},z_{\max}]\times\prod_{k=1}^n[v_{k,\min},v_{k,\max}]$. Here $z_{\min}$ and $z_{\max}$ are the lower and upper truncation bounds for the normalized log-price $z=\log(S/S_0)$.

The HJB solution at time $t$ depends only on instruments with $\tau_i\ge t$. We encode this dependence with a temporal mask at the branch input:
\begin{equation*}
  \tilde\lambda_{i,j}(t) = \lambda_{i,j} \cdot \mathbf{1}_{\{t \le \tau_i\}},
  \qquad i=1,\ldots,N_T,\; j=1,\ldots,N_{K,i}.
\end{equation*}
Let $b=(b_k)_{k=1}^{d_f}:\R^m\to\R^{d_f}$ and $f=(f_k)_{k=1}^{d_f}:\R^{d+1}\to\R^{d_f}$ be the branch and trunk networks, with common output dimension $d_f$. Centering the branch outputs at zero dual input gives
{
\begin{equation}
  \mathcal{G}_\vartheta(\bla)(\bm{x},t)
  = \sum_{k=1}^{d_f}
    \bigl[b_k(\tilde\bla(t))-b_k(\bm0)\bigr]f_k(\bm{x},t),
\label{eq:our_deeponet}
\end{equation}
}
\par\noindent Both networks are independently parameterized modified multilayer perceptrons (MLPs) following \citet{wang2021learning}. The branch $b$ acts directly on $\tilde\bla(t)$, while the full trunk mapping $f(\bm x,t)$ incorporates the random Fourier map \citep{rahimi2007random}
{
\begin{equation*}
\gamma(\bm y)=\begin{bmatrix}\cos(2\pi B\bm y)\\ \sin(2\pi B\bm y)\end{bmatrix},
\qquad \bm y=(\bm x^\top,t)^\top,\quad B\in\R^{n_F\times(d+1)}.
\end{equation*}
}
\par\noindent The frequency matrix $B$ is sampled once and held fixed; $n_F$ is the number of frequencies.

To train this approximation between maturities, we use the conjugate $F^*$ in \cref{eq:cost_conjugate} to form the HJB residual
{
\begin{equation*}
\mathcal N[\mathcal G_\vartheta(\bla)](\bm x,t)
:=\partial_t\mathcal G_\vartheta(\bla)(\bm x,t)
+F^*\!\left(t,\bm x,\nabla_{\bm x}\mathcal G_\vartheta(\bla)(\bm x,t),
\tfrac12\nabla_{\bm x}^2\mathcal G_\vartheta(\bla)(\bm x,t)\right).
\end{equation*}
}
The pricing identity \cref{eq:price_identity} also motivates training the neural pricing functions $\mathcal G_{\vartheta,i,j}(\bla)(\bm x,t):=\partial_{\lambda_{i,j}}\mathcal G_\vartheta(\bla)(\bm x,t)$. Differentiating the HJB residual in $\lambda_{i,j}$ gives
{
\begin{equation*}
\mathcal N_0[\mathcal G_{\vartheta,i,j}(\bla)](\bm x,t)
:=\partial_t\mathcal G_{\vartheta,i,j}(\bla)(\bm x,t)
+\alpha^*\cdot\nabla_{\bm x}\mathcal G_{\vartheta,i,j}(\bla)(\bm x,t)
+\tfrac12\operatorname{tr}\!\left(\beta^*\nabla_{\bm x}^2\mathcal G_{\vartheta,i,j}(\bla)(\bm x,t)\right).
\end{equation*}
}
\par\noindent Here $\alpha^*$ and $\beta^*$ are the characteristics in \cref{eq:optimal_characteristics}, with the feedback \cref{eq:beta11_rough} evaluated from spatial derivatives of $\mathcal G_\vartheta(\bla)$ rather than the exact solution $\phi_{\bla}$.

We enforce these interior equations at sampled collocation points. Specifically, sample $N$ dual vectors $\bla^{(s)}$, $s=1,\ldots,N$, and $Q_s$ sites $(\bm x_j^{(s)},t_j^{(s)})$, $j=1,\ldots,Q_s$, for each vector: there are $\sum_{s=1}^N Q_s$ samples ($NQ$ when $Q_s=Q$). Write $\widehat{\E}_{\mathrm{int}}$ for empirical averaging, using the collocation batch for interior losses and the maturity batch for jump losses. With nonnegative sample weights $w_{\mathrm{HJB}}$ and $w_{\partial_\lambda}$, the primary loss is
{
\begin{equation}
  \mathcal{L}_{\mathrm{HJB}}(\vartheta)
  =\widehat{\E}_{\mathrm{int}}\!\left[
  w_{\mathrm{HJB}}(\bla)
  \bigl|\mathcal N[\mathcal G_\vartheta(\bla)](\bm x,t)\bigr|^2\right].
\label{eq:loss_hjb}
\end{equation}
}
\par\noindent Each pair comprises a lifted state $\bm x_j^{(s)}\in\R^d$ and a time $t_j^{(s)}$ between consecutive maturities. Spatial points may be shared across dual samples, $\bm x_j^{(s)}=\bm x_j$. Samples at $\bla=\bm0$ may receive higher weights to emphasize accuracy at the reference model.

We also penalize the pricing-PDE residuals to train the dual derivatives. The weight $w_{\partial_\lambda}(\bla)$ controls their emphasis relative to the primary HJB loss at each dual input:
{
\begin{equation}
  \mathcal{L}_{\partial_\lambda}(\vartheta)
  =\widehat{\E}_{\mathrm{int}}\!\left[
  w_{\partial_\lambda}(\bla)
  \sum_{i=1}^{N_T}\sum_{j=1}^{N_{K,i}}
  \mathbf1_{\{t\le\tau_i\}}
  \left|\mathcal N_0[\mathcal G_{\vartheta,i,j}(\bla)](\bm x,t)\right|^2\right].
\label{eq:loss_hjb_lam}
\end{equation}
}
\par\noindent Including derivative information targets the quantities used in calibration and may aid convergence of the pricing approximation. This adapts the supervised-training principle of learning function values and derivatives jointly; \citet{czarnecki2017sobolev} report improved accuracy and data efficiency in supervised settings.

\subsubsection{Maturity, boundary, and anchor losses}
\label{sec:other_losses}

The maturity conditions supply the payoff data for the interior equations. At each $\tau_k$, the network jump must equal the dual-weighted sum $\sum_{j=1}^{N_{K,k}}\lambda_{k,j}G_{k,j}(\bm x)$ of the payoffs expiring there. The left and right traces use the same state and time query, with the expiring dual inputs retained on the left and masked out on the right. Let $R_k(\bla,\bm x)$ denote the error in this jump condition. With a nonnegative sample weight $w_{\mathrm{jmp}}$, the value-jump penalty is
{
\begin{equation}
\begin{aligned}
R_k(\bla,\bm x)&:=\mathcal G_\vartheta(\bla)(\bm x,\tau_k^-)-\mathcal G_\vartheta(\bla)(\bm x,\tau_k^+)
-\sum_{j=1}^{N_{K,k}}\lambda_{k,j}G_{k,j}(\bm x),\\
\mathcal L_{\mathrm{jmp}}(\vartheta)
&=\widehat{\E}_{\mathrm{int}}\!\left[\frac{w_{\mathrm{jmp}}(\bla)}{N_T}
\sum_{k=1}^{N_T}|R_k(\bla,\bm x)|^2\right].
\end{aligned}
\label{eq:loss_jmp}
\end{equation}
}
\par\noindent At $T=\tau_{N_T}$ the right trace is zero because all inputs are masked out and the branch is centered; thus the same loss includes the terminal payoff condition.

Spatial boundary conditions close the equations on the truncated domain. For example, consider European calls or puts with normalized strike $K_{i,j}$, with prices expressed in units of $S_0$. Since $G_{i,j}$ includes discounting to time zero, the asymptotic spot-boundary targets for an active instrument ($t<\tau_i$) are
{
\begin{equation*}
\begin{aligned}
&\mathcal G_{\vartheta,i,j}(\bla)(z_{\min},\bm v,t)=
\begin{cases}
0,&\text{call},\\
K_{i,j}e^{-r\tau_i}-e^{z_{\min}-rt-q(\tau_i-t)},&\text{put},
\end{cases}\\[2pt]
&\mathcal G_{\vartheta,i,j}(\bla)(z_{\max},\bm v,t)=
\begin{cases}
e^{z_{\max}-rt-q(\tau_i-t)}-K_{i,j}e^{-r\tau_i},&\text{call},\\
0,&\text{put}.
\end{cases}
\end{aligned}
\end{equation*}
}
\par\noindent We impose zero curvature at the chosen upper-factor boundary $\bm v^+$. At the zero-variance boundary, $V(t,\bm v)=g_0^n(t)+\sum_{k=1}^n w_kv_k=0$, it is the aggregate variance that vanishes, not each factor $v_k$. The limiting operator of the local lifted Heston model then gives the second closure below:
{
\begin{equation*}
\begin{aligned}
&\partial_{v_kv_k}\mathcal G_{\vartheta,i,j}(\bla)(z,\bm v^+,t)=0,\qquad k=1,\ldots,n,\\
&\left[\partial_t+(r-q)\partial_z-\sum_{k=1}^n x_kv_k\partial_{v_k}\right]
\mathcal G_\vartheta(\bla)(z,\bm v,t)=0,\qquad V(t,\bm v)=0.
\end{aligned}
\end{equation*}
}
\par\noindent The empirical squared deviations from these spot targets and factor closures form the boundary loss $\mathcal L_{\mathrm{bd}}$.

Together, the preceding losses train the network from PDE and payoff information. We supplement these constraints with a direct pricing signal at $\bla=\bm0$, where \cref{eq:price_identity} identifies the exact dual derivatives with reference prices $c_{i,j}^{\mathrm{ref}}$. The supervised anchor is
{
\begin{equation}
  \mathcal{L}_{\mathrm{anc}}(\vartheta) = \omega_s \cdot \frac{1}{m}\sum_{i,j}
    \left(\frac{\partial_{\lambda_{i,j}}\mathcal{G}_\vartheta(\bm{0})(\bm{x}_0,0) - c_{i,j}^\mathrm{ref}}
         {\mathcal{V}_{i,j}}\right)^2,
\label{eq:loss_anc}
\end{equation}
}
\par\noindent where $\mathcal{V}_{i,j}$ is the Black--Scholes vega at the reference price and $\omega_s\ge0$ is the full supervised-loss weight at training update $s$. This term provides local supervision of the pricing Jacobian without requiring price labels throughout the dual domain. It guides training at $\bla=\bm0$. Accuracy at other dual inputs must still be assessed.

\subsection{Offline training and online calibration}
\label{sec:algorithm}

Offline training proceeds in two stages. We first train the network using only the physics and maturity constraints (Stage~A), minimizing
\begin{equation*}
  \calL^{(A)} = \calL_{\mathrm{HJB}} + \calL_{\partial_\lambda}
               + \calL_{\mathrm{jmp}}
               + \calL_{\mathrm{bd}},
\end{equation*}
\par\noindent with the components defined in Sections~\ref{sec:hjb_loss}--\ref{sec:other_losses}. In Stage~B we fine-tune the resulting network by adding the reference-price anchor and minimizing
\begin{equation*}
  \calL^{(B)} = \calL^{(A)} + \calL_{\mathrm{anc}},
\end{equation*}
\par\noindent with the anchor weight already included in \cref{eq:loss_anc}. Both pricing accuracy and physics residuals are monitored during fine-tuning.

\label{sec:calibration}

After offline training, we freeze the network weights and calibrate to a new target vector $\bm c^{\mathrm{mkt}}$ by varying only the dual input. The pricing derivatives supply the surrogate prices
{
\begin{equation}\label{eq:network_prices}
  \hat{c}_{i,j}({\bla})
  = \mathcal G_{\vartheta,i,j}(\bla)(\bm x_0,0)
  = \partial_{\lambda_{i,j}}\mathcal G_\vartheta(\bla)(\bm x_0,0).
\end{equation}
}
The online \sweepedit{calibration} objective is the vega-adjusted mean-squared pricing error:
\begin{equation}
  \min_{{\bla} \in [-\Lambda,\Lambda]^{m}}
  \calL_{\mathrm{calib}}({\bla})
  = \frac{1}{m} \sum_{i=1}^{N_T}\sum_{j=1}^{N_{K,i}}
    \left(
      \frac{\hat{c}_{i,j}({\bla}) - c_{i,j}^{\mathrm{mkt}}}
           {\mathcal{V}_{i,j}}
    \right)^{2}.
\label{eq:calib_obj}
\end{equation}
Here $\mathcal V_{i,j}$ is the Black--Scholes vega at the target price, held fixed during \sweepedit{calibration}. \sweepedit{Denote the resulting dual vector by} $\hat\bla$.
\sweepedit{We solve \cref{eq:calib_obj} by bounded least squares.}

The \sweepedit{surrogate prices} remain subject to the neural approximation errors discussed in Section~\ref{sec:error_analysis}. To \sweepedit{construct the calibrated model}, we evaluate the feedback \cref{eq:beta11_rough} using $\mathcal G_\vartheta(\hat\bla)$ in place of $\phi_{\hat\bla}$. Substituting this spot variance into \cref{eq:optimal_characteristics} gives the \sweepedit{calibrated model's drift} $\alpha^*$ and covariance matrix $\beta^*$, with the variance-factor dynamics of the reference model unchanged.

{
\begin{algorithm}[!htbp]
\caption{\sweepedit{Online calibration with a trained operator}}
\label{alg:lifted_calibration}
\begin{algorithmic}[1]
\Require Trained operator $\mathcal G_\vartheta$ with fixed weights, \sweepedit{a reference model}, instrument grid, and dual box $[-\Lambda,\Lambda]^m$.
\For{each new target price vector $\bm c^{\mathrm{mkt}}$}
\State Evaluate surrogate prices $\hat c_{i,j}(\bla)=\partial_{\lambda_{i,j}}\mathcal G_\vartheta(\bla)(\bm x_0,0)$ as functions of the dual input.
\State \sweepedit{Determine $\hat\bla$ by minimizing the vega-adjusted pricing objective \cref{eq:calib_obj} over $[-\Lambda,\Lambda]^m$.}
\State For state--time queries $(\bm x,t)$, compute $\partial_z\mathcal G_\vartheta(\hat\bla)(\bm x,t)$ and $\partial_{zz}\mathcal G_\vartheta(\hat\bla)(\bm x,t)$.
\State Substitute these derivatives into \cref{eq:beta11_rough} to \sweepedit{compute the spot-variance function} $\beta_{11}^*(t,\bm x)$.
\State Insert $\beta_{11}^*$ into \cref{eq:optimal_characteristics} to obtain the drift $\alpha^*$ and covariance $\beta^*$, retaining the variance-factor dynamics of the reference model.
\State Output $\hat\bla$ and the \sweepedit{calibrated local model} with drift $\alpha^*$ and covariance matrix $\beta^*$ from \cref{eq:optimal_characteristics}.
\EndFor
\end{algorithmic}
\end{algorithm}
}

\subsection{Error analysis}
\label{sec:error_analysis}

\sweepedit{At a dual input $\bla$, we compare the price obtained by differentiating the network with the price associated with the exact HJB solution.}
{
\begin{equation*}
c_{i,j}^{\mathrm{NN}}(\bla)
  =\partial_{\lambda_{i,j}}\mathcal G_\vartheta(\bla)(\bm x_0,0),\qquad 
  c_{i,j}^{\mathrm{exact}}(\bla)
  =\partial_{\lambda_{i,j}}\phi_{\bla}(\bm x_0,0).
\end{equation*}
}
\par\noindent We measure price discrepancies using the vega-weighted RMS norm on the instrument grid, $\|\bm a\|_{\mathcal V,2}=[m^{-1}\sum_{i,j}(a_{i,j}/\mathcal V_{i,j})^2]^{1/2}$, with fixed positive target vegas. This discrete $L^2$ norm averages over the $m$ instruments, not over dual inputs, states, or time. At the \sweepedit{calibrated input} $\hat\bla$, the triangle inequality gives
{
\begin{equation*}
\|\bm c^{\mathrm{NN}}(\hat\bla)-\bm c^{\mathrm{mkt}}\|_{\mathcal V,2}
\le\underbrace{\|\bm c^{\mathrm{NN}}(\hat\bla)-\bm c^{\mathrm{exact}}(\hat\bla)\|_{\mathcal V,2}}_{\text{network approximation error}}
+\underbrace{\|\bm c^{\mathrm{exact}}(\hat\bla)-\bm c^{\mathrm{mkt}}\|_{\mathcal V,2}}_{\text{exact-model target mismatch}}.
\end{equation*}
}

The first term motivates training the dual pricing derivatives through the pricing-PDE, maturity, boundary, and anchor losses. Residual-based PDE estimates relate solution errors to PDE and trace residuals under suitable stability assumptions \citep{zeinhofer2024unified}, while derivative-informed operator learning supports explicitly training sensitivities \citep{olearyroseberry2024dino,cho2025sobolev}. These results motivate reducing the residuals and improving collocation coverage, but do not supply a certified error bound for the nonlinear, degenerate HJB and its learned dual derivatives considered here. Such a bound would require stability and sampling estimates for this particular system.

The second term is the remaining market mismatch of the exact model at the selected dual input. Its size depends on the attainable prices within $[-\Lambda,\Lambda]^m$ and on the optimization procedure.

\section{\reviewmark{Numerical experiments}}
\label{sec:experiments}

\sweepedit{We calibrate local Heston and local lifted Heston models to call prices generated by their affine counterparts. We vary one parameter of the target model at a time, keeping the reference model fixed, and calibrate to each target separately with DeepONet.} \sweepedit{We price Heston calls by the Fourier-cosine method \citep{fang2008novel} and lifted Heston calls by Fourier inversion \citep{carr1999option}.}

\subsection{\reviewmark{Experiment settings}}
\label{sec:network_details}

\reviewmark{All experiments use European call options. We set $Z_0=0$ ($S_0=1$), $r=q=0$, and $T=0.5$. The penalty parameters entering \cref{eq:beta11_rough} are $p=4$ and $c_s=0.1$. \sweepedit{The reference parameters are}}
{
\begin{equation*}
\begin{aligned}
  \text{Heston:}\quad
  &(V_0,\kappa,\theta,\sweepedit{\nu},\bar\rho)=(0.04,0.5,0.04,0.16,-0.4),\\
  \text{Lifted Heston ($n=3,5$):}\quad
  &(V_0,\kappa,\theta,\nu,\bar\rho,H)=(0.02,0.3,0.02,0.3,-0.7,0.1).
\end{aligned}
\end{equation*}
}
The \sweepedit{calibration grid $\mathcal C$} has $N_T = 5$ equally spaced maturities $\tau_i = iT/N_T$ and
$N_K = 5$ strikes per maturity, placed at log-strikes
\[
  \sweepedit{\log K_{i,j}}
  = \Bigl(-k_{r} + (j-1)\tfrac{2k_{r}}{N_{K}-1}\Bigr)\sqrt{V_{0}\sweepedit{\tau_{i}}},
  \quad j = 1,\ldots,N_{K},
\]
\par\noindent with $k_r = 1.5$, \sweepedit{giving $m=|\mathcal C|=N_T N_K=25$ calls. The held-out grid $\mathcal H$ uses the same strike rule at the intermediate maturities $0.15$, $0.25$, $0.35$ and $0.45$ years, giving $|\mathcal H|=20$ calls.}

\sweepedit{We write $\bar\rho$ for the reference correlation and $\rho$ for the target correlation. We use $\bla\in[-2,2]^{25}$ for local Heston and $\bla\in[-3,3]^{25}$ for local lifted Heston. We resample dual vectors and space--time points at each update, including simulated reference states in the lifted experiments.}

\sweepedit{The branch and trunk networks each have width and output dimension $128$, with $\tanh$ activations and $64$ fixed Fourier frequencies in the trunk. We use five layers for local Heston and seven for local lifted Heston. A first-order expansion of prices at $\bla=\bm0$ gives the DeepONet calibration for local Heston and an initial guess for the lifted models.}

\sweepedit{Let $I_{i,j}(c)$ denote the implied volatility corresponding to price $c$ for call $(i,j)$ on either grid. At the calibrated dual vector $\hat\bla$, we define the calibration and held-out errors in basis points by}
{
\begin{equation}\label{eq:iv_errors}
E_{\mathrm{cal}}=\frac{10^4}{|\mathcal C|}\sum_{(i,j)\in\mathcal C}
 \bigl|I_{i,j}(c_{i,j}^{\mathrm{cal}}(\hat\bla))-I_{i,j}(c_{i,j}^{\mathrm{mkt}})\bigr|,\quad
 E_{\mathrm{held}}=\frac{10^4}{|\mathcal H|}\sum_{(i,j)\in\mathcal H}
 \bigl|I_{i,j}(c_{i,j}^{\mathrm{held}}(\hat\bla))-I_{i,j}(c_{i,j}^{\mathrm{mkt}})\bigr|.
\end{equation}
}%
\par\noindent\sweepedit{Here $c_{i,j}^{\mathrm{cal}}$ is the price used in calibration. At $\hat\bla$, we substitute the spot variance from \cref{eq:beta11_rough} into \cref{eq:optimal_characteristics} to obtain the calibrated model. We simulate each held-out call under this model and average the discounted payoff differences from the reference model, adding back the reference price to obtain $c_{i,j}^{\mathrm{held}}$ before IV inversion. We also report the mean absolute relative error (MARE) in percent, dividing each absolute IV difference by the target IV before averaging.}

\subsection{\sweepedit{Calibration of the local Heston model}}
\label{sec:case_heston}

\label{sec:case1_results}

\sweepedit{Table~\ref{tab:training_results} compares the local Heston validation losses before and after we add the reference-price anchor in Stage~B. At $\bla=\bm0$, the vega-scaled root mean squared price error falls from $9.71\!\times\!10^{-4}$ to $9.33\!\times\!10^{-6}$, a reduction by a factor of about $100$. The total validation loss changes only from $6.25\!\times\!10^{-4}$ to $6.24\!\times\!10^{-4}$.}
\begin{table}[!htbp]
\centering
\caption{\reviewmark{Local Heston loss components after Stage~A and Stage~B. PDE combines the primary HJB and pricing-PDE losses; maturity is the payoff-jump loss. Both include the weighted samples at $\bla=\bm0$.}}
\label{tab:training_results}
\setlength{\tabcolsep}{3pt}
\small
\begin{tabular}{@{}lccccc@{}}
\toprule
Stage & Total & PDE & Maturity & Boundary & Price anchor \\
\midrule
Stage A & \reviewmark{$6.25\!\times\!10^{-4}$} & \reviewmark{$1.43\!\times\!10^{-4}$} & \reviewmark{$4.68\!\times\!10^{-4}$} & \reviewmark{$1.43\!\times\!10^{-5}$} & \reviewmark{$\text{---}$} \\
Stage B & \reviewmark{$6.24\!\times\!10^{-4}$} & \reviewmark{$1.42\!\times\!10^{-4}$} & \reviewmark{$4.67\!\times\!10^{-4}$} & \reviewmark{$1.43\!\times\!10^{-5}$} & \reviewmark{$8.70\!\times\!10^{-9}$} \\
\bottomrule
\end{tabular}
\par\smallskip
\begin{minipage}{\linewidth}
\footnotesize Entries average fixed-validation evaluations over the domain and pricing region after each training stage. Stage A excludes the price anchor.
\end{minipage}
\end{table}

\sweepedit{We next use the trained network to calibrate the local Heston model to each target. Over the parameter ranges reported in Table~\ref{tab:timing}, which we selected after calibration, the calibration error remains below $0.001$ bp. The mean absolute component of $\hat\bla$ is $0.153$, and pricing the $25$ calls at fixed $\bla$ takes $0.74$ ms on average.}

\begingroup
\setlength{\intextsep}{7pt plus 1pt minus 1pt}
\setlength{\textfloatsep}{8pt plus 1pt minus 1pt}
\setlength{\floatsep}{7pt plus 1pt minus 1pt}
\captionsetup[figure]{skip=4pt}
\begin{figure}[!htbp]
\centering
\includegraphics[width=\linewidth]{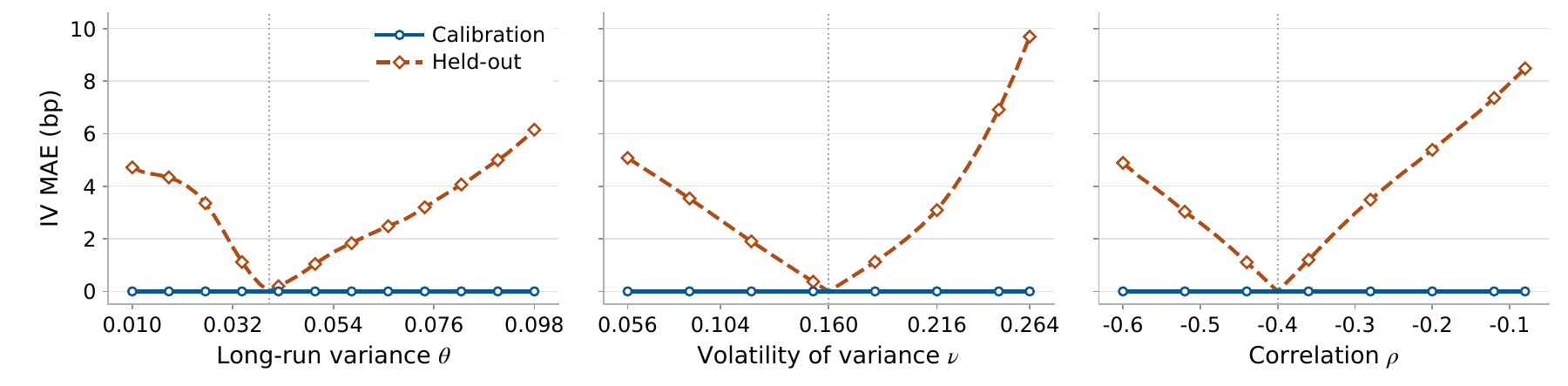}
\caption{\sweepedit{DeepONet calibration and held-out errors for local Heston with $\bla\in[-2,2]^{25}$. Each panel varies one parameter. Dotted lines mark the reference values $(\theta,\nu,\rho)=(0.04,0.16,-0.4)$. The calibration error lies along the horizontal axis at this scale.}}
\label{fig:heston_sensitivity}
\end{figure}
\begin{table}[H]
\centering
\caption{\sweepedit{DeepONet calibration and held-out errors for local Heston with $\bla\in[-2,2]^{25}$. Pricing time is the mean time on one CPU thread to obtain all $25$ model prices by differentiating the trained DeepONet at fixed $\bla$ as in \eqref{eq:network_prices}. For the held-out calls, we simulate $32{,}768$ antithetic paths with $600$ full-truncation Euler steps, using the reference payoff on the same paths as a control variate. SE is the mean IV standard error across calls and targets. For each call, we divide the price standard error by Black--Scholes vega at the estimated IV.}}
\label{tab:timing}
\footnotesize
\setlength{\tabcolsep}{2pt}
\renewcommand{\arraystretch}{1.08}
\begin{tabular*}{\linewidth}{@{\extracolsep{\fill}}l*{6}{r}@{}}
\toprule
& \multicolumn{2}{c}{Calibration error} & \multicolumn{3}{c}{Held-out error} & Pricing time \\
\cmidrule(lr){2-3}\cmidrule(lr){4-6}\cmidrule(lr){7-7}
Target & MAE (bp) & MARE (\%) & MAE (bp) & MARE (\%) & SE (bp) & (ms) \\
\midrule
$\theta\in[0.010,0.098]$ & $<0.001$ & $<0.001$ & 2.95 & 0.15 & 0.97 & 0.74 \\
$\nu\in[0.056,0.264]$ & $<0.001$ & $<0.001$ & 3.18 & 0.16 & 0.79 & 0.72 \\
$\rho\in[-0.60,-0.08]$ & $<0.001$ & $<0.001$ & 3.77 & 0.19 & 1.16 & 0.78 \\
\midrule
All distinct targets & $<0.001$ & $<0.001$ & 3.30 & 0.17 & 0.99 & 0.74 \\
\bottomrule
\end{tabular*}
\end{table}

\sweepedit{At the reference target, $\hat\bla=\bm0$ reproduces the reference prices at both the calibration and intermediate maturities. Across the reported targets, however, the mean held-out error is $3.30$ bp. For comparison, the alternating direction implicit (ADI) scheme gives a mean calibration error below $0.001$ bp and a mean held-out error of $3.50$ bp on the same targets (Appendix~\ref{app:adi_local}).}

\sweepedit{Figure~\ref{fig:heston_sensitivity} shows how the two errors in \eqref{eq:iv_errors} vary with each target parameter. While the calibration error remains close to zero, the held-out error generally increases as the target moves away from the reference. It reaches its maximum of $9.69$ bp at $\nu=0.264$. Averaging over each parameter range, we find the largest held-out error when varying $\rho$ ($3.77$ bp).}

\sweepedit{As $\rho$ approaches zero, the target smile becomes less skewed. Since the reference correlation remains fixed, the calibrated spot variance must vary across spot levels to reproduce this change in skew (Appendix~\ref{app:heston_surfaces}). Outside the reported correlation range, the mean held-out error is $8.91$ bp. Extending all three sweeps to their full ranges raises the overall mean from $3.30$ to $4.20$ bp.}

\FloatBarrier
\subsection{\sweepedit{Calibration of local lifted Heston models}}
\label{sec:case_rough}
\label{sec:case_rough_results}

\sweepedit{Table~\ref{tab:rough_training} compares the validation losses in Stages~A and~B for the three- and five-factor models. The reference-price anchor reduces the vega-scaled root mean squared price error at $\bla=\bm0$ from $6.97\!\times\!10^{-3}$ to $2.20\!\times\!10^{-5}$ for $n=3$ and from $4.09\!\times\!10^{-2}$ to $2.10\!\times\!10^{-5}$ for $n=5$. Despite this improvement at the reference point, the total validation loss increases for both factor counts. For five factors, the maturity loss more than doubles, outweighing the decrease in the PDE loss.}

\begin{table}[H]
\centering
\caption{\sweepedit{Local lifted Heston loss components on the same fixed validation samples in both stages. As in Table~\ref{tab:training_results}, PDE combines the HJB and pricing-PDE losses, maturity measures the value jump, and boundary includes the closure at $V=0$.}}
\label{tab:rough_training}
\small
\setlength{\tabcolsep}{4pt}
\begin{tabular}{@{}lccccc@{}}
\toprule
\multicolumn{6}{l}{\textbf{Panel A: $n=3$}} \\
Stage & Total & PDE & Maturity & Boundary & Price anchor \\
\midrule
Stage A & $7.05\!\times\!10^{-4}$ & $1.82\!\times\!10^{-4}$ & $4.34\!\times\!10^{-4}$ & $8.95\!\times\!10^{-5}$ & --- \\
Stage B & $1.39\!\times\!10^{-3}$ & $1.94\!\times\!10^{-4}$ & $1.07\!\times\!10^{-3}$ & $1.20\!\times\!10^{-4}$ & $4.82\!\times\!10^{-8}$ \\
\midrule
\multicolumn{6}{l}{\textbf{Panel B: $n=5$}} \\
Stage & Total & PDE & Maturity & Boundary & Price anchor \\
\midrule
Stage A & $1.44\!\times\!10^{-3}$ & $7.65\!\times\!10^{-4}$ & $5.14\!\times\!10^{-4}$ & $1.59\!\times\!10^{-4}$ & --- \\
Stage B & $1.67\!\times\!10^{-3}$ & $4.44\!\times\!10^{-4}$ & $1.13\!\times\!10^{-3}$ & $9.64\!\times\!10^{-5}$ & $4.40\!\times\!10^{-8}$ \\
\bottomrule
\end{tabular}
\end{table}

\sweepedit{Counting the reference target once, the mean calibration error is $1.73$ bp for three factors and $1.86$ bp for five (Table~\ref{tab:lifted_results}). The mean absolute component of $\hat\bla$ increases from $1.02$ to $1.04$, while pricing the $25$ calls at fixed $\bla$ takes $0.63$ and $0.80$ ms, respectively.}

\begin{table}[!htbp]
\centering
\caption{\sweepedit{DeepONet calibration and held-out errors for local lifted Heston with $\bla\in[-3,3]^{25}$. Pricing time is the mean time on one CPU thread to estimate all $25$ model prices in \eqref{eq:network_prices} with the trained DeepONet at fixed $\bla$. For both factor counts, we simulate $126{,}976$ antithetic paths with $100$ Euler steps and implicit factor decay, using the reference payoff on the same paths as a control variate. SE is the mean IV standard error, computed as in Table~\ref{tab:timing}.}}
\label{tab:lifted_results}
\footnotesize
\setlength{\tabcolsep}{2pt}
\renewcommand{\arraystretch}{1.08}
\begin{tabular*}{\linewidth}{@{\extracolsep{\fill}}l*{6}{r}@{}}
\toprule
& \multicolumn{2}{c}{Calibration error} & \multicolumn{3}{c}{Held-out error} & Pricing time \\
\cmidrule(lr){2-3}\cmidrule(lr){4-6}\cmidrule(lr){7-7}
Target & MAE (bp) & MARE (\%) & MAE (bp) & MARE (\%) & SE (bp) & (ms) \\
\midrule
\multicolumn{7}{l}{\textit{Three factors}} \\
$\theta\in[0.01,0.10]$ & 2.80 & 0.20 & 8.58 & 0.62 & 0.73 & 0.61 \\
$\nu\in[0.25,0.40]$ & 0.88 & 0.07 & 7.70 & 0.59 & 0.51 & 0.61 \\
$\rho\in[-0.80,-0.50]$ & 1.57 & 0.13 & 8.39 & 0.71 & 0.83 & 0.66 \\
$H\in[0.05,0.25]$ & 0.32 & 0.02 & 5.37 & 0.38 & 0.41 & 0.60 \\
\midrule
\multicolumn{7}{l}{\textit{Five factors}} \\
$\theta\in[0.01,0.10]$ & 3.45 & 0.24 & 11.71 & 0.83 & 0.84 & 0.75 \\
$\nu\in[0.25,0.40]$ & 0.92 & 0.07 & 8.34 & 0.66 & 0.57 & 0.81 \\
$\rho\in[-0.80,-0.50]$ & 1.35 & 0.11 & 9.92 & 0.87 & 0.93 & 0.83 \\
$H\in[0.05,0.25]$ & 0.33 & 0.02 & 6.36 & 0.45 & 0.48 & 0.93 \\
\bottomrule
\end{tabular*}
\end{table}

\begin{figure}[H]
\centering
\includegraphics[width=\linewidth]{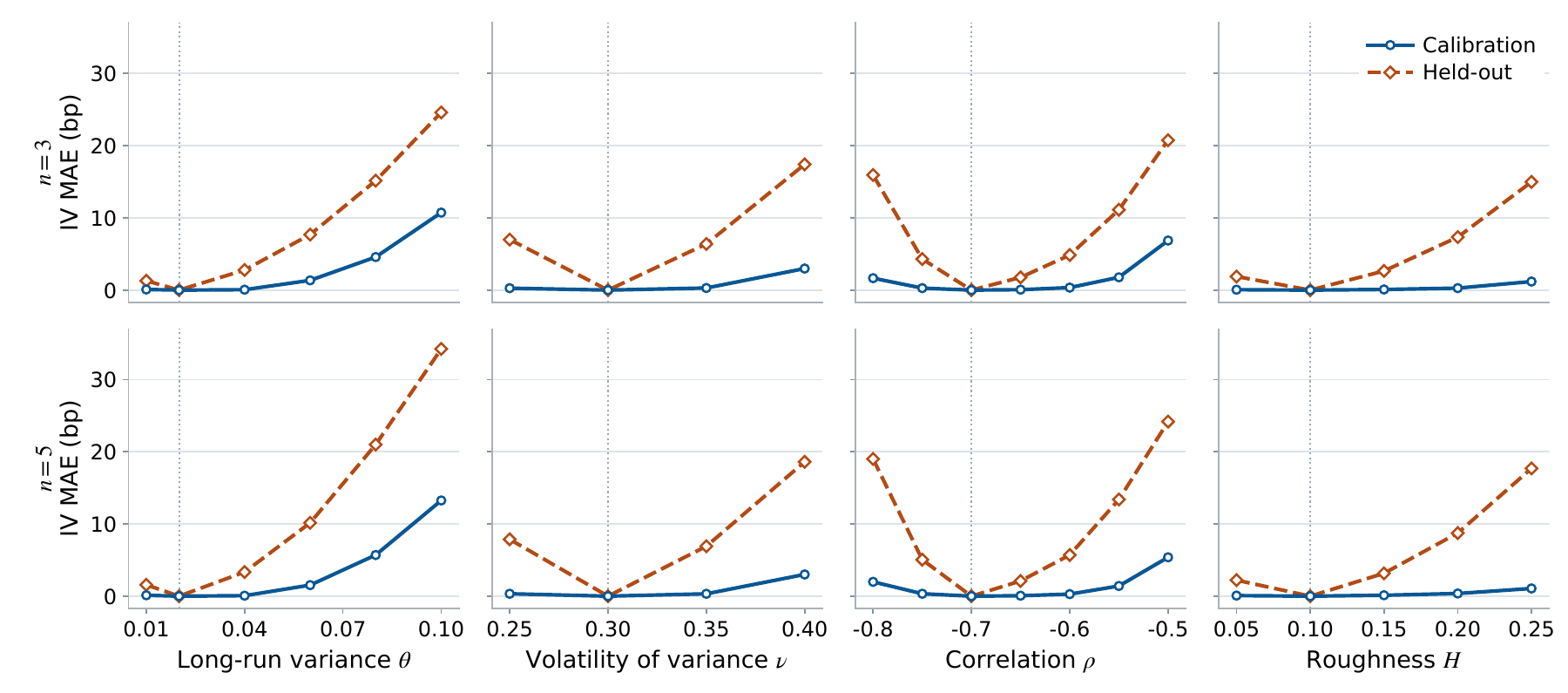}
\caption{\sweepedit{DeepONet calibration and held-out errors for local lifted Heston with three factors (top) and five factors (bottom) and $\bla\in[-3,3]^{25}$. Each column varies one parameter. Dotted lines mark the reference values $(\theta,\nu,\rho,H)=(0.02,0.30,-0.70,0.10)$.}}
\label{fig:lifted}
\end{figure}

\sweepedit{At intermediate maturities, the mean held-out error rises to $8.83$ bp for three factors and $10.78$ bp for five. For comparison, the coarse-grid ADI scheme gives mean calibration and held-out errors of $4.99$ and $17.80$ bp for the five-factor model (Appendix~\ref{app:lifted_adi}).}

\sweepedit{As Figure~\ref{fig:lifted} shows, both errors peak at $\theta=0.10$, five times the reference level. Raising $\theta$ increases expected variance at positive maturities. Since calibration leaves the variance dynamics unchanged, spot variance must compensate for this increase. The calibration and held-out errors reach $10.73$ and $24.60$ bp for three factors, and $13.25$ and $34.23$ bp for five.}

\sweepedit{Changes in roughness have a more pronounced effect between calibration dates. The parameter $H$ governs the decay of the variance kernel and hence the term structure of option prices. At $H=0.25$, the calibration errors are only $1.18$ and $1.06$ bp for three and five factors, yet the held-out errors reach $14.98$ and $17.69$ bp, respectively.}

\endgroup

\FloatBarrier

\section{\reviewmark{Conclusions}}
\label{sec:conclusions}
\label{sec:practical}

\reviewmark{The lifted formulation separates the variance dynamics specified by the reference model from the local spot variance determined by calibration. The feedback formula shows how the dual variables associated with the option price constraints modify the spot variance while preserving the variance-factor dynamics. Taking the kernel to be constant recovers local Heston, so the same calibration argument applies to both local Heston and local lifted Heston.}

\reviewmark{For a fixed reference model and option grid, changes in market quotes affect the optimal dual vector but leave the HJB solution operator unchanged. This distinction makes it possible to train DeepONet once and reuse it across calibrations. As new quotes arrive, each evaluation of the pricing map replaces a backward HJB solve.}

\sweepedit{The computational advantage is especially pronounced as the number of volatility factors increases. A tensor-product grid grows exponentially with the number of factors, whereas evaluating the trained operator requires no such grid. For local lifted Heston, DeepONet maintained high calibration accuracy. On one CPU thread, pricing all $25$ calls at a fixed dual vector took an average of $0.63$ ms with three factors and $0.80$ ms with five.}

\reviewmark{The held-out error reveals a limitation that the calibration error alone does not capture. At intermediate maturities, the calibrated models were less accurate on average, particularly for targets with high long-run variance. These findings concern the model-generated quotes and grids studied here. Since the three- and five-factor experiments use different reference and target prices, their comparison does not establish convergence as the number of factors increases. Testing additional strikes and path-dependent claims remains an open question.}

\begingroup\brokenpenalty=10000 \sweepedit{Three changes could further improve DeepONet performance. A wider dual domain for both training and calibration could reduce the calibration error when the current bounds are active. Denser sampling of dual vectors and space--time points could help the network capture local variations in the solution. Finally, supervised prices at several nonzero dual vectors could complement the single anchor at $\bla=\bm0$.}\par\endgroup

\FloatBarrier

\setlength{\bibsep}{3pt plus 1pt minus 1pt}
\renewcommand{\bibfont}{\normalfont\normalsize\raggedright}

\appendix
\newcommand{\appendixsection}[1]{%
  \refstepcounter{section}%
  \section*{Appendix~\thesection. #1}%
  \addcontentsline{toc}{section}{Appendix~\thesection. #1}}
\appendixsection{Local Heston dual variables and calibrated surfaces}
\label{app:heston_surfaces}

\sweepedit{Each component $\hat\lambda_{i,j}$ of the calibrated dual vector $\hat\bla$ weights the payoff at strike $K_{i,j}$ and maturity $\tau_i$. Together, these weights adjust the spot variance $\beta_{11}^*$ through \cref{eq:beta11_rough} to match new prices, keeping the reference variance dynamics and spot--variance covariance fixed.}

\begingroup
\begin{figure}[H]
\centering
\begin{subfigure}[t]{.415\linewidth}
  \centering
  \includegraphics[width=\linewidth]{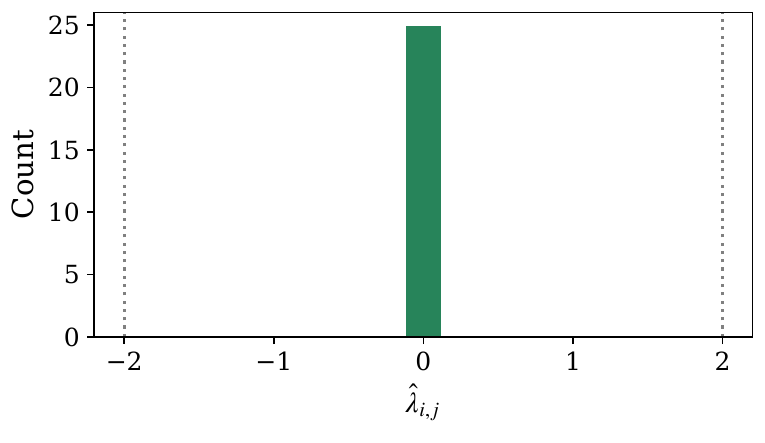}
  \caption{Anchor case.}
\end{subfigure}\hspace{.045\linewidth}
\begin{subfigure}[t]{.415\linewidth}
  \centering
  \includegraphics[width=\linewidth]{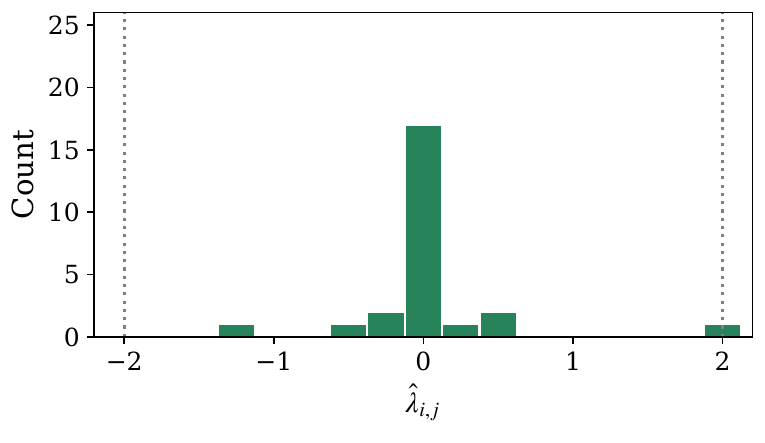}
  \caption{Target $\rho=-0.08$.}
\end{subfigure}
\caption{Optimized dual variables $\hat\lambda_{i,j}$ ($i,j=1,\ldots,5$) for local Heston. Dotted lines mark the bounds of the dual box $[-2,2]^{25}$.}
\label{fig:case1_lambda_dist}
\end{figure}

\sweepedit{Figure~\ref{fig:case1_lambda_dist} compares the dual weights for the reference target and a change in correlation. At the reference target, $\hat\bla=\bm0$ leaves the model unchanged. With target correlation $\rho=-0.08$ instead of $\bar\rho=-0.40$, the weights have both signs and a mean absolute value of $0.250$.}

\begin{figure}[H]
\centering
\sweepedit{\textbf{Anchor case}}\\[1pt]
\begin{subfigure}[t]{.355\linewidth}
  \centering
  \includegraphics[width=\linewidth]{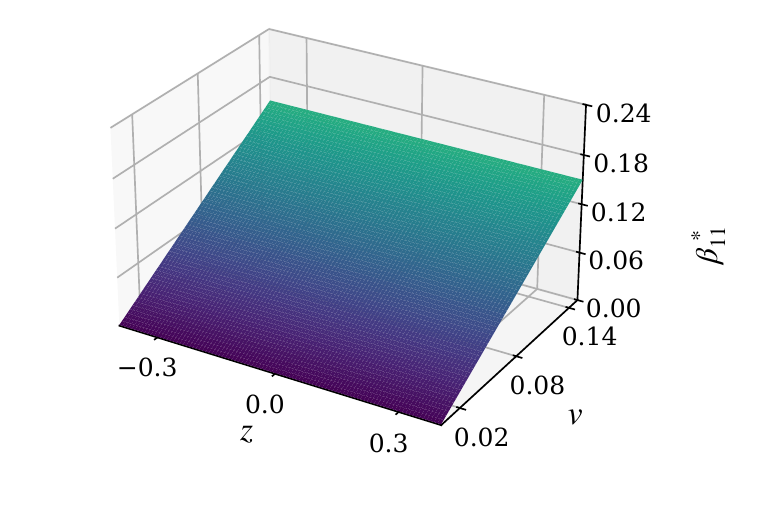}
  \caption{Spot variance $\beta_{11}^*$.}
\end{subfigure}\hspace{.045\linewidth}
\begin{subfigure}[t]{.355\linewidth}
  \centering
  \includegraphics[width=\linewidth]{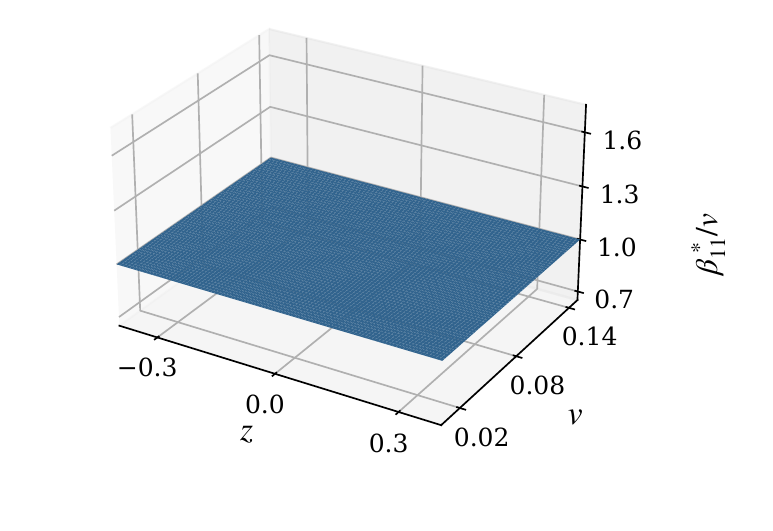}
  \caption{Ratio $\beta_{11}^*/v$.}
\end{subfigure}\\[4pt]
\sweepedit{\textbf{Target $\rho=-0.08$}}\\[1pt]
\begin{subfigure}[t]{.355\linewidth}
  \centering
  \includegraphics[width=\linewidth]{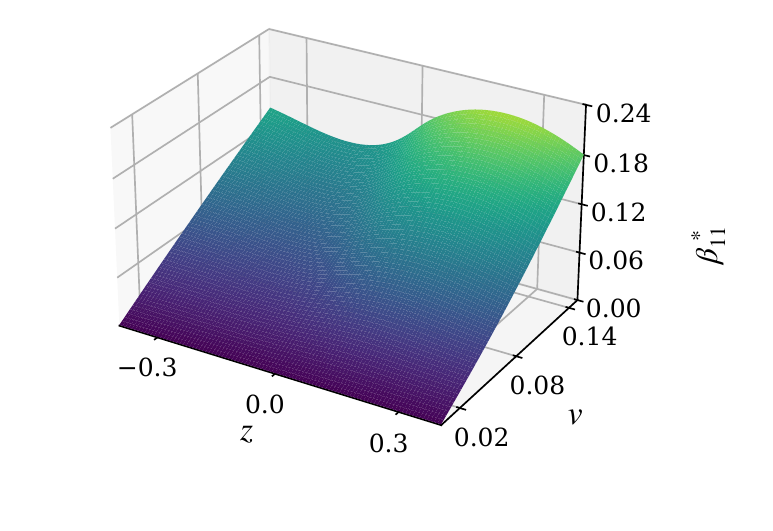}
  \caption{Spot variance $\beta_{11}^*$.}
\end{subfigure}\hspace{.045\linewidth}
\begin{subfigure}[t]{.355\linewidth}
  \centering
  \includegraphics[width=\linewidth]{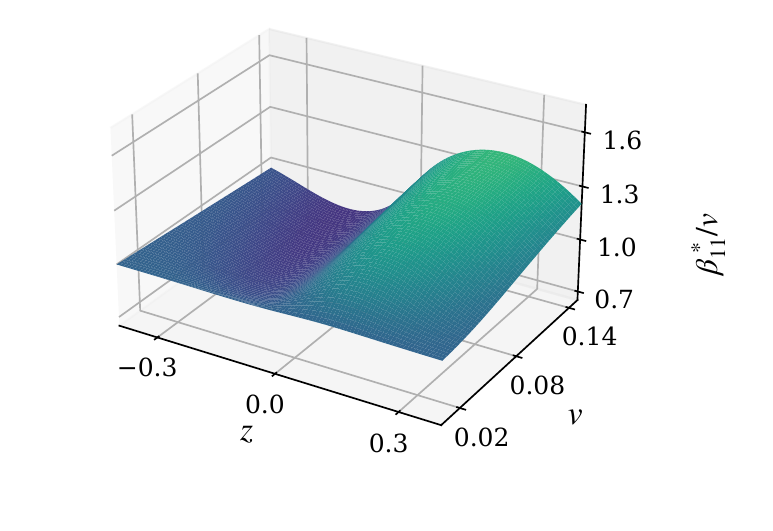}
  \caption{Ratio $\beta_{11}^*/v$.}
\end{subfigure}
\caption{Time-averaged local Heston spot variance (left) and its ratio to the variance state $v$ (right). All panels use the same grid, with $z\in[-0.4,0.4]$ and $v\in[0.001,0.15]$.}
\label{fig:case1_ref_guo_group}
\end{figure}

\sweepedit{Figure~\ref{fig:case1_ref_guo_group} shows the corresponding spot variance and its ratio to the reference variance, averaged over $20$ equally spaced time midpoints. The sign of $(\partial_{zz}-\partial_z)\mathcal G_\vartheta(\hat\bla)$ determines whether $\beta_{11}^*/v$ lies above or below one. At the reference target, this curvature vanishes, so the ratio equals one throughout. For the less negative target correlation, the implied volatility skew is less negative. At the last maturity, the target calls are cheaper at the lowest strike and more expensive at the highest strike. The calibrated feedback reduces spot variance just below the initial spot and raises it just above, weakening the negative skew while keeping the reference covariance fixed.}

\begin{figure}[H]
\centering
\sweepedit{\textbf{Target $\theta=0.010$}}\\[1pt]
\begin{subfigure}[t]{.310\linewidth}
  \centering
  \includegraphics[width=\linewidth]{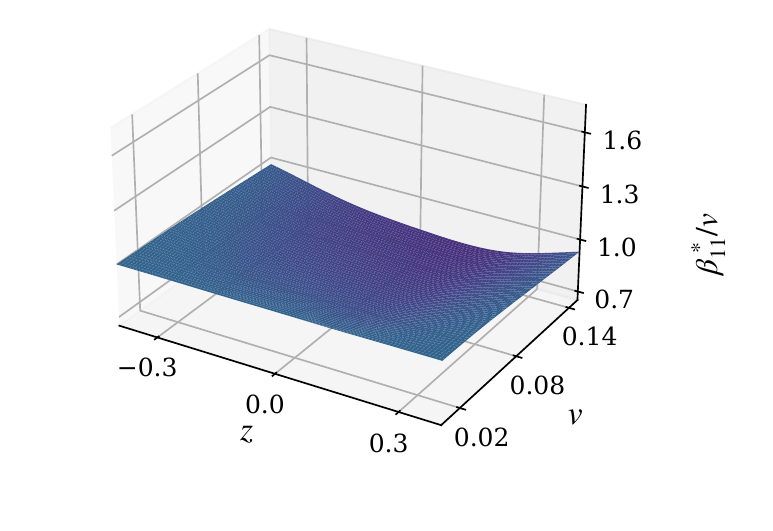}
  \caption{Time average.}
\end{subfigure}\hfill
\begin{subfigure}[t]{.310\linewidth}
  \centering
  \includegraphics[width=\linewidth]{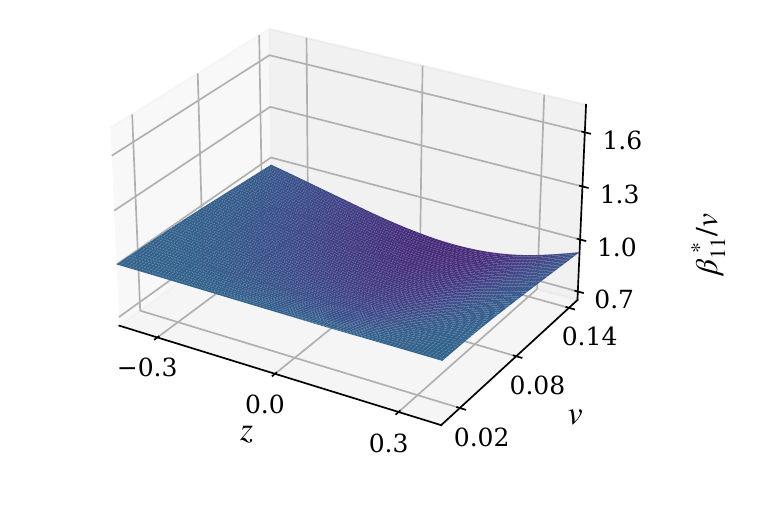}
  \caption{$t=0.25$.}
\end{subfigure}\hfill
\begin{subfigure}[t]{.310\linewidth}
  \centering
  \includegraphics[width=\linewidth]{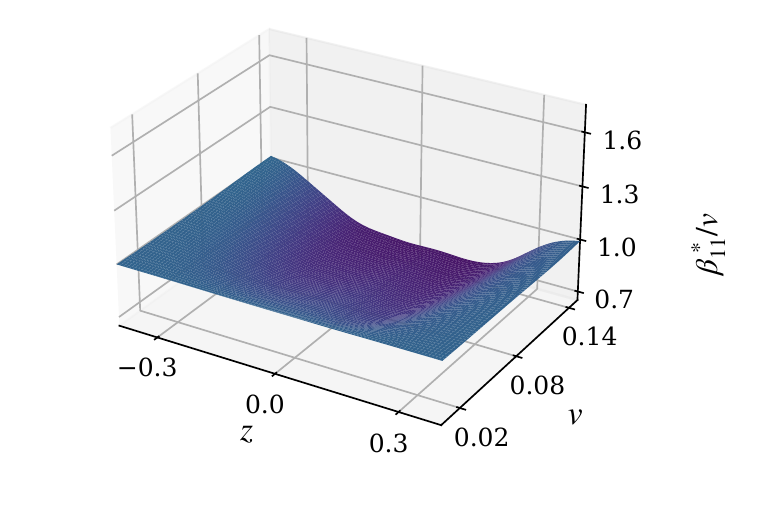}
  \caption{$t=T^-$.}
\end{subfigure}\\[5pt]
\sweepedit{\textbf{Target $\theta=0.098$}}\\[1pt]
\begin{subfigure}[t]{.310\linewidth}
  \centering
  \includegraphics[width=\linewidth]{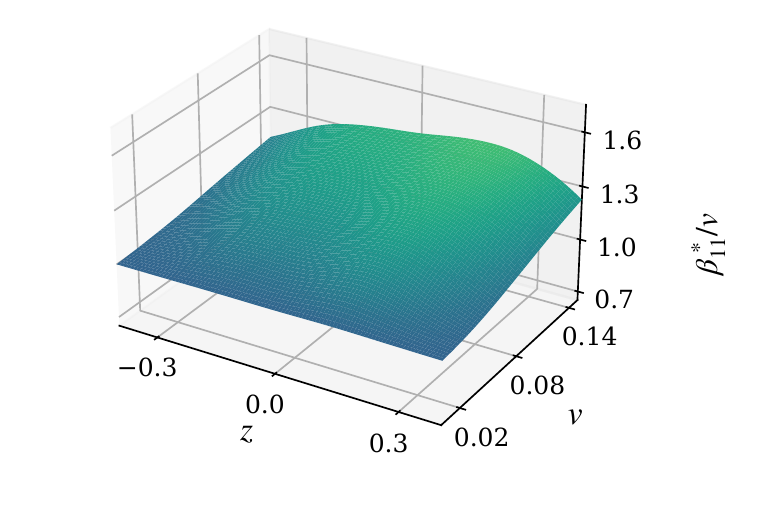}
  \caption{Time average.}
\end{subfigure}\hfill
\begin{subfigure}[t]{.310\linewidth}
  \centering
  \includegraphics[width=\linewidth]{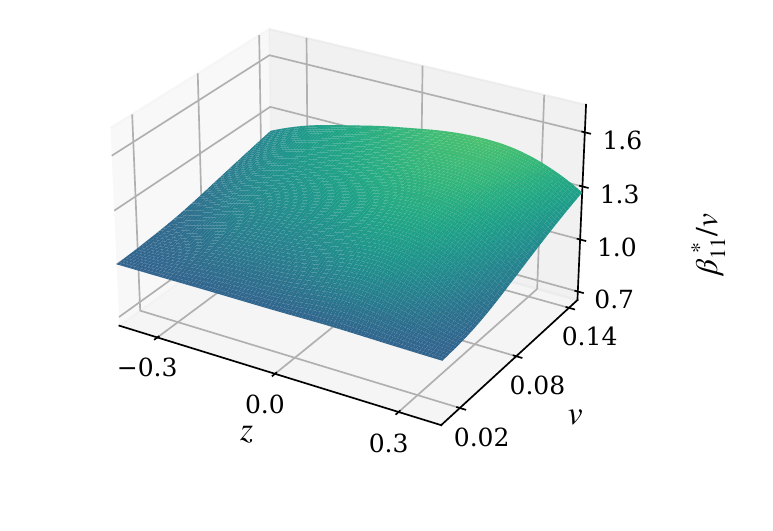}
  \caption{$t=0.25$.}
\end{subfigure}\hfill
\begin{subfigure}[t]{.310\linewidth}
  \centering
  \includegraphics[width=\linewidth]{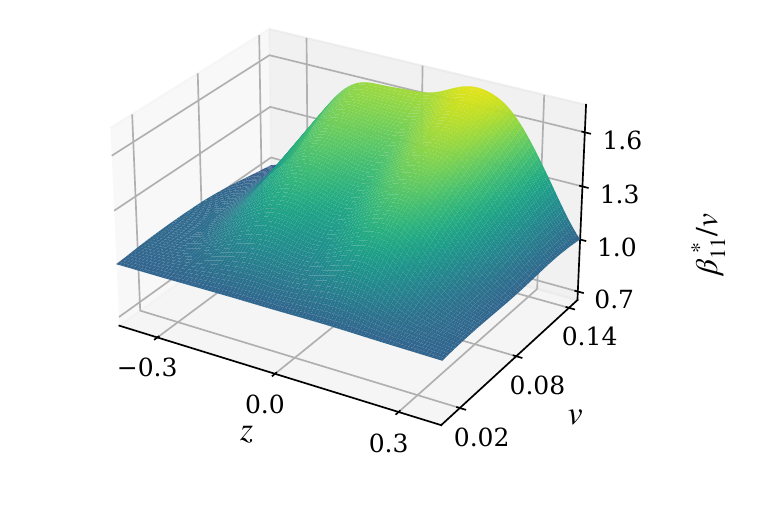}
  \caption{$t=T^-$.}
\end{subfigure}
\caption{Variance ratio $\beta_{11}^*/v$ at the lower and upper endpoints of the long-run variance sweep. The right column uses the left limit at $T=0.5$.}
\label{fig:case1_varLevel}
\end{figure}

\sweepedit{Figure~\ref{fig:case1_varLevel} compares the variance ratios at the two endpoints of the long-run variance sweep. Changing $\theta$ shifts prices in the same direction across strikes. The lower target $\theta=0.010$ calls for cheaper options, and the calibrated weights create a trough in the variance ratio near $z=0$. The higher target $\theta=0.098$ produces a ridge there. In both cases the reference process still reverts to $0.04$. The adjustment acts through the variance of log spot, with only the final maturity's payoffs still active in the right column.}

\begin{figure}[!htbp]
\centering
\sweepedit{\textbf{Target $\nu=0.056$}}\\[1pt]
\begin{subfigure}[t]{.310\linewidth}
  \centering
  \includegraphics[width=\linewidth]{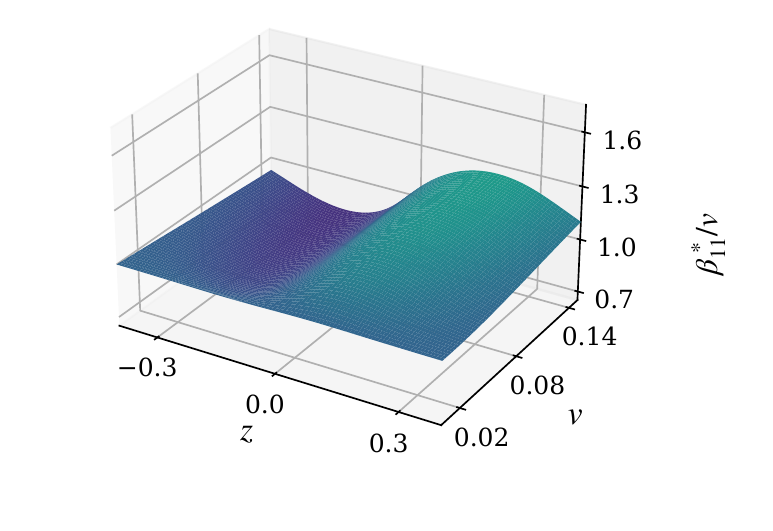}
  \caption{Time average.}
\end{subfigure}\hfill
\begin{subfigure}[t]{.310\linewidth}
  \centering
  \includegraphics[width=\linewidth]{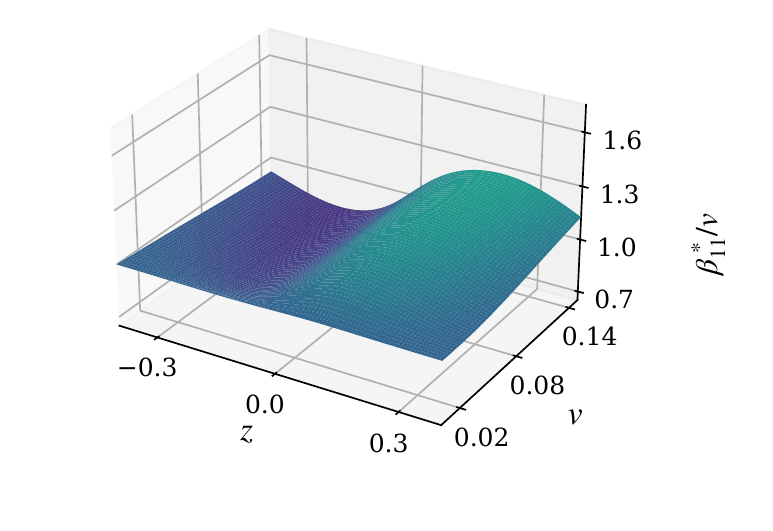}
  \caption{$t=0.25$.}
\end{subfigure}\hfill
\begin{subfigure}[t]{.310\linewidth}
  \centering
  \includegraphics[width=\linewidth]{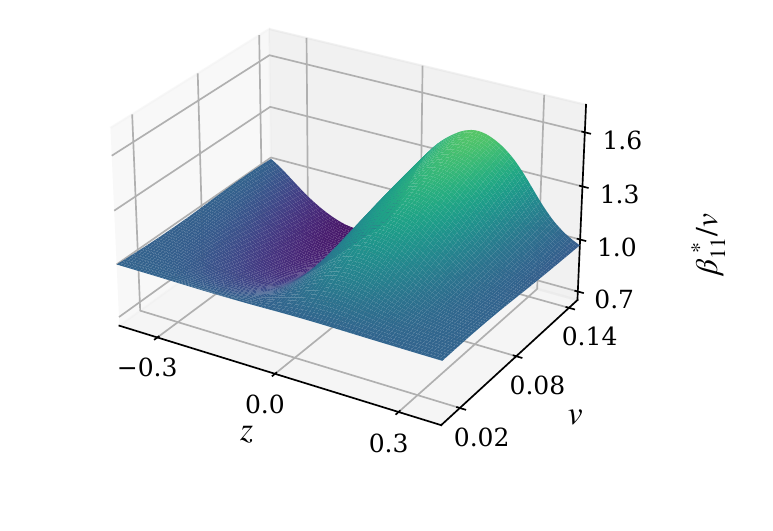}
  \caption{$t=T^-$.}
\end{subfigure}\\[5pt]
\sweepedit{\textbf{Target $\nu=0.264$}}\\[1pt]
\begin{subfigure}[t]{.310\linewidth}
  \centering
  \includegraphics[width=\linewidth]{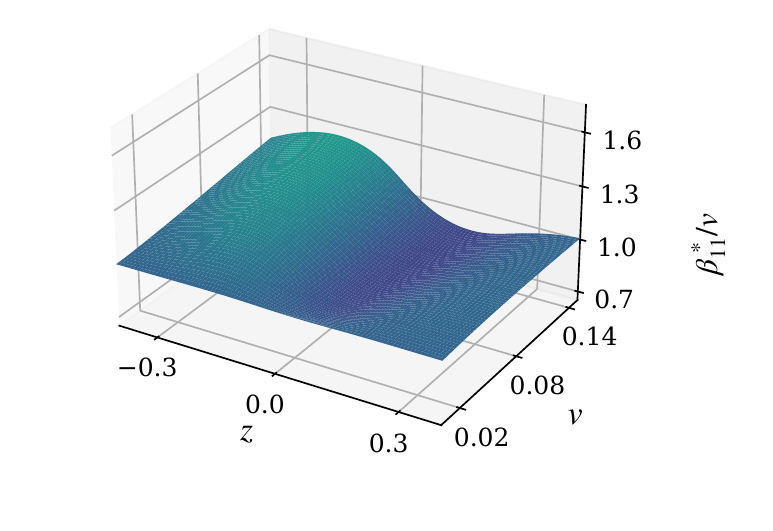}
  \caption{Time average.}
\end{subfigure}\hfill
\begin{subfigure}[t]{.310\linewidth}
  \centering
  \includegraphics[width=\linewidth]{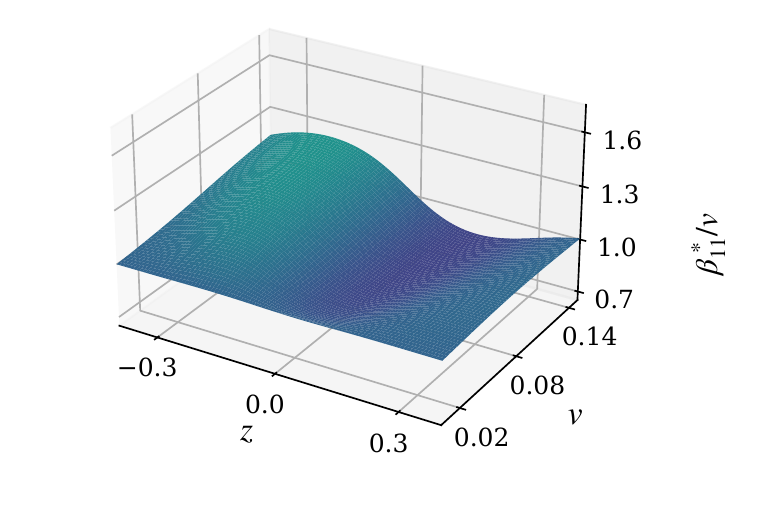}
  \caption{$t=0.25$.}
\end{subfigure}\hfill
\begin{subfigure}[t]{.310\linewidth}
  \centering
  \includegraphics[width=\linewidth]{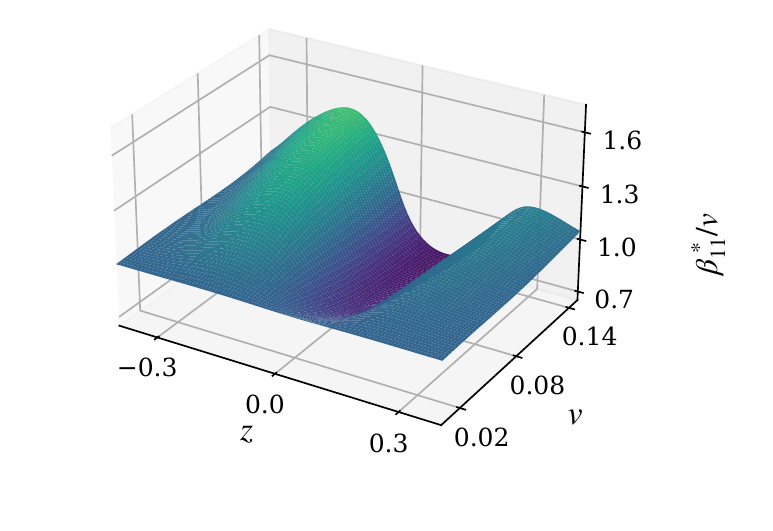}
  \caption{$t=T^-$.}
\end{subfigure}
\caption{Variance ratio $\beta_{11}^*/v$ at the lower and upper endpoints of the volatility-of-volatility sweep. The two targets have the same long-run variance and mean-reversion speed.}
\label{fig:case1_nu}
\end{figure}

\sweepedit{Figure~\ref{fig:case1_nu} shows how changes in volatility of volatility affect the variance ratio across spot levels. The two targets require nearly the same mean absolute dual weight ($0.212$ and $0.228$), yet the adjustments have opposite slopes. At $v\approx0.08$, moving from $z=-0.2$ to $z=0.2$ raises the time-averaged variance ratio from $0.84$ to $1.20$ for $\nu=0.056$ and lowers it from $1.19$ to $0.94$ for $\nu=0.264$. This reversal is consistent with the target prices at the last maturity. Lowering $\nu$ makes the lowest-strike call cheaper and the highest-strike call more expensive, while raising $\nu$ reverses both changes.}

\endgroup
\FloatBarrier

\appendixsection{Comparison of DeepONet and ADI}
\label{app:adi}
\sweepedit{We use the Douglas alternating direction implicit (ADI) scheme with policy iteration \citep[Algorithm~2]{guo2022calibration} to solve the HJB equation at each dual iterate. Both methods use the same targets, dual bounds and held-out simulation settings. Timings cover pricing at a fixed dual vector and exclude optimization and simulation.}

\subsection{\texorpdfstring{\sweepedit{Local Heston}}{Local Heston}}\label{app:adi_local}
\begin{figure}[H]
\centering
\includegraphics[width=\linewidth]{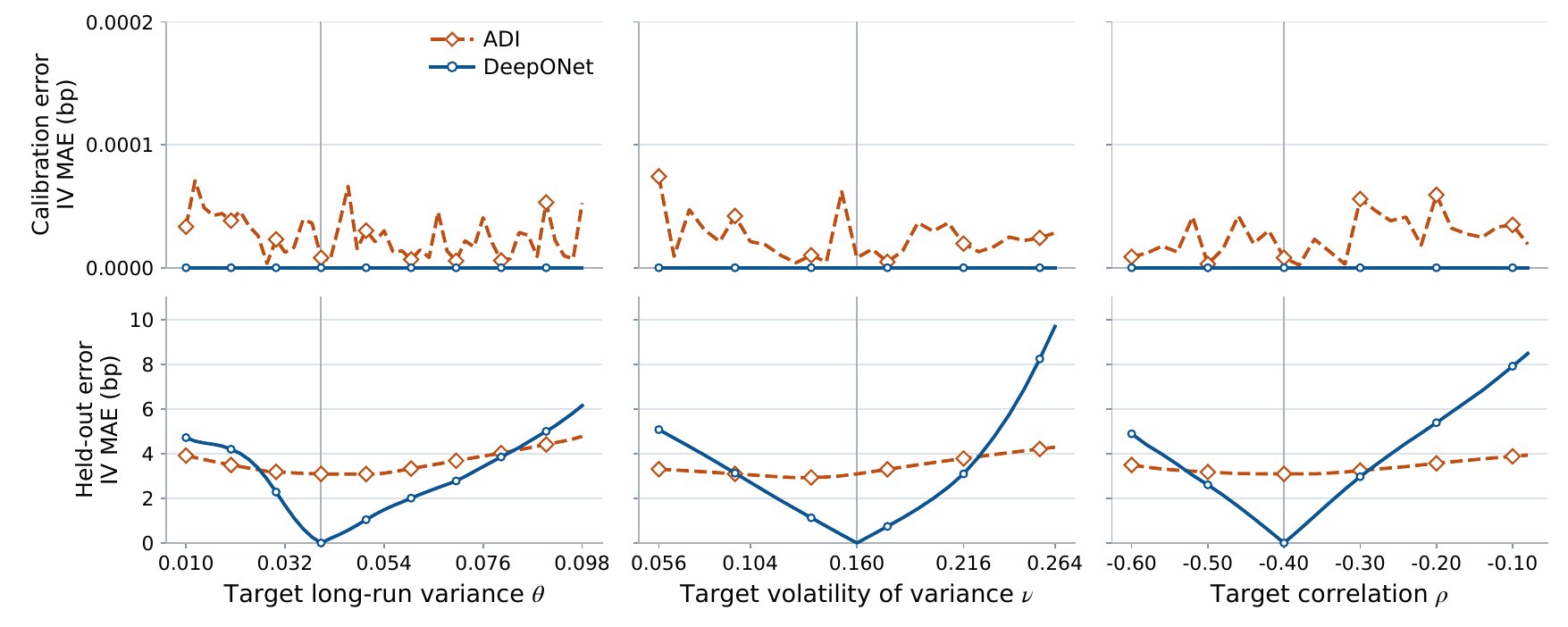}
\caption{\sweepedit{Local Heston errors for ADI and DeepONet with $\bla\in[-2,2]^{25}$. The rows show calibration (top) and held-out (bottom) errors. The columns and reference values follow Figure~\ref{fig:heston_sensitivity}.}}
\label{fig:adi_local}
\end{figure}
\begin{table}[H]
\centering
\caption{\sweepedit{Local Heston calibration and held-out errors for ADI and DeepONet with $\bla\in[-2,2]^{25}$. The first three rows average over targets obtained by varying one parameter. The last row averages over all distinct targets. Douglas ADI uses policy iteration with $\theta_{\mathrm{ADI}}=1$ on a $151\times151$ grid with $150$ time steps. Pricing time measures one evaluation of all $25$ calls at fixed $\bla$ on one CPU thread. Both methods use the held-out simulation in Table~\ref{tab:timing}.}}
\label{tab:adi_local}
\footnotesize
\setlength{\tabcolsep}{0.7pt}
\renewcommand{\arraystretch}{1.08}
\begin{tabular*}{\linewidth}{@{\extracolsep{\fill}}l*{12}{r}@{}}
\toprule
& \multicolumn{4}{c}{Calibration error} & \multicolumn{6}{c}{Held-out error} & \multicolumn{2}{c}{Pricing time} \\
\cmidrule(lr){2-5}\cmidrule(lr){6-11}\cmidrule(lr){12-13}
& \multicolumn{2}{c}{ADI} & \multicolumn{2}{c}{DeepONet} & \multicolumn{3}{c}{ADI} & \multicolumn{3}{c}{DeepONet} & ADI & DeepONet \\
\cmidrule(lr){2-3}\cmidrule(lr){4-5}\cmidrule(lr){6-8}\cmidrule(lr){9-11}
\makebox[79pt][l]{Target} & \shortstack[r]{MAE\\(bp)} & \shortstack[r]{MARE\\(\%)} & \shortstack[r]{MAE\\(bp)} & \shortstack[r]{MARE\\(\%)} & \shortstack[r]{MAE\\(bp)} & \shortstack[r]{MARE\\(\%)} & \shortstack[r]{SE\\(bp)} & \shortstack[r]{MAE\\(bp)} & \shortstack[r]{MARE\\(\%)} & \shortstack[r]{SE\\(bp)} & (ms) & (ms) \\
\midrule
$\theta\in[0.010,0.098]$ & $<0.001$ & $<0.001$ & $<0.001$ & $<0.001$ & 3.61 & 0.18 & 0.96 & 2.95 & 0.15 & 0.97 & 958.7 & 0.74 \\
$\nu\in[0.056,0.264]$ & $<0.001$ & $<0.001$ & $<0.001$ & $<0.001$ & 3.41 & 0.17 & 0.82 & 3.18 & 0.16 & 0.79 & 928.6 & 0.72 \\
$\rho\in[-0.60,-0.08]$ & $<0.001$ & $<0.001$ & $<0.001$ & $<0.001$ & 3.37 & 0.17 & 1.08 & 3.77 & 0.19 & 1.16 & 985.1 & 0.78 \\
\midrule
All distinct targets & $<0.001$ & $<0.001$ & $<0.001$ & $<0.001$ & 3.50 & 0.18 & 0.97 & 3.30 & 0.17 & 0.99 & 954.8 & 0.74 \\
\bottomrule
\end{tabular*}
\end{table}

\sweepedit{Table~\ref{tab:adi_local} and Figure~\ref{fig:adi_local} show that both methods achieve a calibration error below $0.001$ bp. The mean held-out error is $3.50$ bp for ADI and $3.30$ bp for DeepONet. At $\nu=0.264$, however, ADI gives $4.29$ bp and DeepONet $9.69$ bp. Over the full sweeps, the ranking reverses, with mean held-out errors of $3.65$ and $4.20$ bp, respectively. Changes in $\rho$ outside the reported range account for most of this reversal, with held-out errors of $4.56$ bp for ADI and $8.91$ bp for DeepONet.}

\sweepedit{The mean absolute component of $\hat\bla$ is $0.173$ for ADI and $0.153$ for DeepONet. At the reference target, DeepONet reproduces the reference prices at $\hat\bla=\bm0$. ADI incurs a pricing error of $4.26$ bp at $\bla=\bm0$ and selects a nonzero dual vector to offset it. This adjustment changes the spot variance between calibration dates, giving a held-out error of $3.09$ bp. Pricing the $25$ calls takes $954.8$ ms for ADI and $0.74$ ms for DeepONet.}
\FloatBarrier

\subsection{\texorpdfstring{\sweepedit{Local lifted Heston}}{Local lifted Heston}}
\label{app:lifted_adi}

\sweepedit{We solve the lifted HJB equation~\eqref{eq:hjb_rough} in all $n+1$ spatial variables by the Douglas ADI scheme with policy iteration \citep[Algorithm~2]{guo2022calibration}. An invertible change of coordinates replaces the $n$ variance factors by the aggregate variance $V(t,\bm v)$ and $n-1$ linear combinations of the shifted factors. The grid has $151$ log spot nodes and $150$ intervals on $[0,0.5]$ for aggregate variance. Eliminating the upper variance boundary leaves $150$ variance nodes. Each remaining coordinate takes the three grid values $0$, $0.02$ and $0.16$.}

\sweepedit{At $\bla=\bm0$, the reference model provides a direct check on pricing accuracy. Relative to Fourier inversion, the ADI prices give an IV MAE of $12.07$ bp for three factors and $17.65$ bp for five across the $25$ calibration calls. For this same reference target, optimizing $\bla$ reduces the calibration errors to $0.28$ and $0.30$ bp, yet the held-out errors remain at $10.39$ and $16.39$ bp. Part of the adjustment in $\hat\bla$ therefore compensates for discretization error even when the target and reference parameters coincide.}

\begin{table}[H]
\centering
\caption{\sweepedit{Calibration and held-out errors for ADI and DeepONet in the three- and five-factor local lifted Heston models. Each row averages over targets obtained by varying the indicated parameter. Both methods use $\bla\in[-3,3]^{25}$ and the held-out simulation in Table~\ref{tab:lifted_results}. Douglas ADI with policy iteration ($\theta_{\mathrm{ADI}}=1$) uses $150$ time steps and $151\times150\times3^{n-1}$ spatial unknowns per step. Pricing time measures one evaluation of all $25$ calls at fixed $\bla$ on one CPU thread.}}
\label{tab:adi_lifted}
\footnotesize
\setlength{\tabcolsep}{0.7pt}
\renewcommand{\arraystretch}{1.08}
\begin{tabular*}{\linewidth}{@{\extracolsep{\fill}}l*{12}{r}@{}}
\toprule
& \multicolumn{4}{c}{Calibration error} & \multicolumn{6}{c}{Held-out error} & \multicolumn{2}{c}{Pricing time} \\
\cmidrule(lr){2-5}\cmidrule(lr){6-11}\cmidrule(lr){12-13}
& \multicolumn{2}{c}{ADI} & \multicolumn{2}{c}{DeepONet} & \multicolumn{3}{c}{ADI} & \multicolumn{3}{c}{DeepONet} & ADI & DeepONet \\
\cmidrule(lr){2-3}\cmidrule(lr){4-5}\cmidrule(lr){6-8}\cmidrule(lr){9-11}
\makebox[79pt][l]{Target} & \shortstack[r]{MAE\\(bp)} & \shortstack[r]{MARE\\(\%)} & \shortstack[r]{MAE\\(bp)} & \shortstack[r]{MARE\\(\%)} & \shortstack[r]{MAE\\(bp)} & \shortstack[r]{MARE\\(\%)} & \shortstack[r]{SE\\(bp)} & \shortstack[r]{MAE\\(bp)} & \shortstack[r]{MARE\\(\%)} & \shortstack[r]{SE\\(bp)} & (ms) & (ms) \\
\midrule
\multicolumn{13}{l}{\textit{Three factors}} \\
$\theta\in[0.01,0.10]$ & 5.77 & 0.41 & 2.80 & 0.20 & 13.09 & 1.01 & 0.93 & 8.58 & 0.62 & 0.73 & 4583.7 & 0.61 \\
$\nu\in[0.25,0.40]$ & 1.32 & 0.11 & 0.88 & 0.07 & 13.35 & 1.17 & 0.85 & 7.70 & 0.59 & 0.51 & 4639.0 & 0.61 \\
$\rho\in[-0.80,-0.50]$ & 2.80 & 0.25 & 1.57 & 0.13 & 11.75 & 1.01 & 1.09 & 8.39 & 0.71 & 0.83 & 4654.1 & 0.66 \\
$H\in[0.05,0.25]$ & 1.33 & 0.10 & 0.32 & 0.02 & 11.24 & 0.94 & 0.66 & 5.37 & 0.38 & 0.41 & 4578.6 & 0.60 \\
\midrule
\multicolumn{13}{l}{\textit{Five factors}} \\
$\theta\in[0.01,0.10]$ & 8.31 & 0.59 & 3.45 & 0.24 & 18.44 & 1.45 & 1.14 & 11.71 & 0.83 & 0.84 & 52209.4 & 0.75 \\
$\nu\in[0.25,0.40]$ & 1.77 & 0.15 & 0.92 & 0.07 & 19.54 & 1.77 & 1.05 & 8.34 & 0.66 & 0.57 & 51910.0 & 0.81 \\
$\rho\in[-0.80,-0.50]$ & 3.40 & 0.32 & 1.35 & 0.11 & 16.39 & 1.43 & 1.30 & 9.92 & 0.87 & 0.93 & 53662.9 & 0.83 \\
$H\in[0.05,0.25]$ & 3.00 & 0.24 & 0.33 & 0.02 & 16.79 & 1.43 & 0.87 & 6.36 & 0.45 & 0.48 & 51698.7 & 0.93 \\
\bottomrule
\end{tabular*}
\end{table}

\sweepedit{Table~\ref{tab:adi_lifted} compares the two methods on the same targets. For three and five factors, respectively, the mean calibration errors are $3.44$ and $4.99$ bp for ADI and $1.73$ and $1.86$ bp for DeepONet. The mean held-out errors are $12.59$ and $17.80$ bp for ADI and $8.83$ and $10.78$ bp for DeepONet. The mean absolute component of $\hat\bla$ is $1.44$ and $1.54$ for ADI, compared with $1.02$ and $1.04$ for DeepONet. These results describe the accuracy of ADI on the specified grid.}

\begin{figure}[H]
\centering
\includegraphics[width=.96\linewidth]{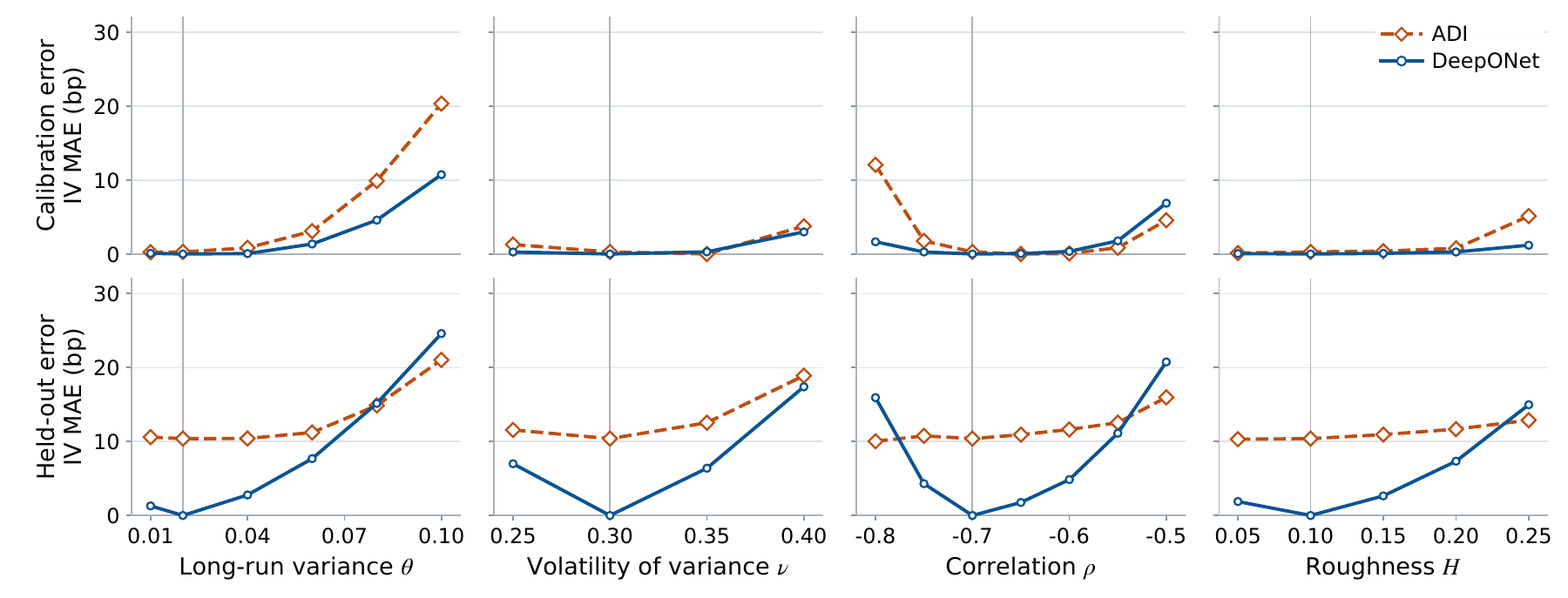}
\caption{\sweepedit{Coarse-grid ADI and DeepONet errors for $n=3$ with $\bla\in[-3,3]^{25}$. The rows show calibration (top) and held-out (bottom) errors. The columns and reference values follow Figure~\ref{fig:lifted}.}}
\label{fig:adi_lifted3}
\end{figure}
\begin{figure}[H]
\centering
\includegraphics[width=.96\linewidth]{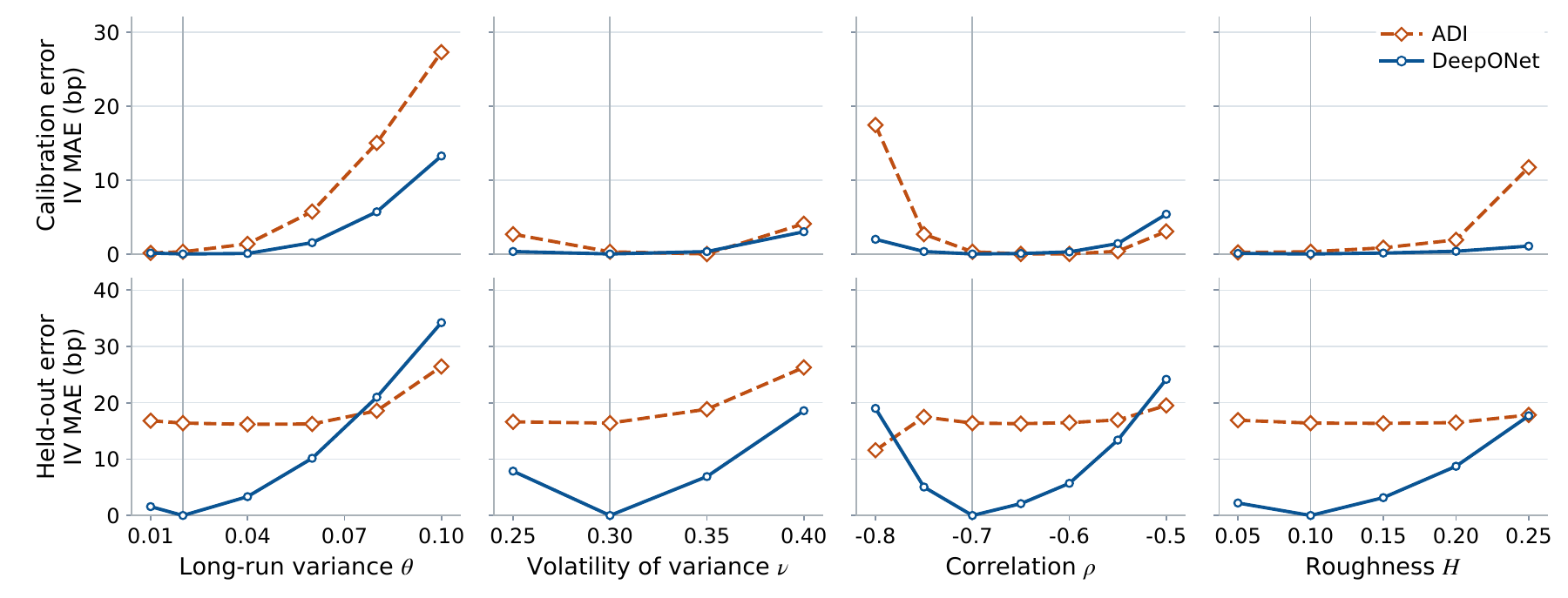}
\caption{\sweepedit{Coarse-grid ADI and DeepONet errors for $n=5$ with $\bla\in[-3,3]^{25}$. The rows show calibration (top) and held-out (bottom) errors. The columns and reference values follow Figure~\ref{fig:lifted}.}}
\label{fig:adi_lifted5}
\end{figure}

\sweepedit{Figures~\ref{fig:adi_lifted3} and~\ref{fig:adi_lifted5} show that the ranking can change between calibration and held-out maturities. At $\theta=0.10$ with five factors, for example, DeepONet gives a smaller calibration error than ADI ($13.25$ versus $27.29$ bp) but a larger held-out error ($34.23$ versus $26.44$ bp).}

\sweepedit{With $m$ nodes along each additional coordinate, each time level contains $151\times150\times m^{n-1}$ unknowns. Refining all these coordinates from $m$ to $m'$ nodes multiplies the grid size by $(m'/m)^{n-1}$. The cost of such refinement therefore grows exponentially with the number of factors. Even with $m=3$, moving from three to five factors increases the grid size ninefold. Mean ADI pricing time rises from $4.64$ to $52.98$ seconds, while DeepONet takes $0.63$ and $0.80$ ms, respectively.}

\end{document}